\documentclass[
  aps,
  prd,
  reprint,
  superscriptaddress,
  nofootinbib,
  amsmath,
  amssymb,
  floatfix
]{revtex4-2}

\usepackage{bm}
\usepackage{booktabs}
\usepackage{graphicx}
\usepackage{xcolor}
\usepackage[hidelinks]{hyperref}

\newcommand{\Msun}{M_{\odot}}
\newcommand{\rchi}{f_\chi}
\newcommand{\mchi}{m_\chi}

\newcommand{\rth}{R_{\rm th}}

\newcommand{\vgr}{v_{\rm gr}}

\begin{document}

\title{Bayesian Inference of Fermionic Dark Matter in White Dwarfs}

\author{Ronaldo V. Lobato}
\email{lobato@cbpf.br}
\affiliation{Centro Brasileiro de Pesquisas Físicas, Rua Dr. Xavier Sigaud 150, Rio de Janeiro, RJ 22290-180, Brazil}

\date{\today}


\begin{abstract}
Can white dwarfs contain a dark-matter core? We test this for a cold fermionic dark component that interacts with ordinary matter only through gravity. We apply radius changes from general-relativistic two-fluid equilibria to finite-temperature reference models and analyze the radii and gravitational redshifts of $45$ hydrogen-atmosphere white dwarfs, assuming that each star carries the same fraction of its structural dark-matter ceiling. The data show no evidence for dark matter. The Bayes factor weakly favors the model without it, $\ln B_{10}=-1.23$, mainly through the prior volume of the dark fraction, and the observed upper limit is typical of data without dark matter: at $1\,{\rm GeV}$ it lies near the median of the limits from simulated dark-matter-free catalogs, at percentile $55.1$. For particle masses $0.1$--$1\,{\rm GeV}$, the $95\%$ upper limit on the dark mass fraction at $0.6\,\Msun$ is $(10.5\text{--}18.1)\times10^{-3}$, or $(10.5\text{--}15.6)\times10^{-3}$ outside $0.25$--$0.5\,{\rm GeV}$, where the structural interpolation is least accurate. This limit marginalizes a shared radius calibration with a $1\%$ Gaussian prior, a redshift zero point with a $1\,{\rm km\,s^{-1}}$ Gaussian prior, and the thin-envelope fraction, and it depends on these priors. Under this population model, dark fractions above this limit are disfavored, and the limit is lower in heavier stars. Fractions expected from capture lie far below this sensitivity, and at $1\,{\rm GeV}$ a minority of stars with larger fractions remains allowed, depending on the occupancy prior. The data do not determine the particle mass; above about $1\,{\rm GeV}$ the limit depends increasingly on the prior, and above about $3\,{\rm GeV}$ it approaches the structural ceiling. Two eclipsing white dwarfs with geometric radii give a weaker, consistent result. The primary likelihood treats catalog radii as independent of the redshifts used in their source fit; at $1\,{\rm GeV}$, a joint fit to Gaia spectra, parallaxes and redshifts gives a limit $15.6\%$ higher.
\end{abstract}

\maketitle

\section{Introduction}

Dark matter dominates the matter content of the Universe, but its particle nature is unknown. Most searches rely on nongravitational interactions, annihilation, decay or production. Compact stars give a complementary probe, because even a dark component that interacts with ordinary matter only through gravity changes the equilibrium structure of the star. White dwarfs (WDs) are well suited to this test. Electron degeneracy pressure sets their mass-radius relation, and astrometry and spectroscopy now measure both quantities with useful precision.

Narain et al.~\cite{Narain2006} computed the structure of compact stars made purely of degenerate fermionic dark matter. Leung et al.~\cite{Leung2013} applied a two-fluid description to white dwarfs with degenerate fermionic dark cores and showed that large cores change the radius and the Chandrasekhar mass. Gravitationally coupled fluids were also studied for boson--fermion stars~\cite{Henriques1990}, mirror matter~\cite{Sandin2009} and dark matter in neutron stars~\cite{Leung2011,Leung2012}, with multi-fluid radial pulsations~\cite{Kain2020}; dark halos supported by vector-mediated self-interactions~\cite{Nelson2019}, self-interacting fermions~\cite{Deliyergiyev2019} and rotating two-fluid equilibria~\cite{ChanRotating2022}. Dark cores also change thermonuclear explosions~\cite{LeungSN2015,ChanSN2021} and accretion-induced collapse~\cite{ChanAIC2023}. Capture, annihilation, heating and ignition constrain nongravitational interactions~\cite{Bramante2015,Graham2018,RamirezQuezada2023,Acevedo2024,Bertone2008,Bell2021}; they are a different problem from the structural one considered here.

Carvalho et al.~\cite{Carvalho2025} computed relativistic two-fluid white dwarfs with dark particles of $0.1$--$10\,{\rm GeV}$ and found large changes in the mass-radius sequence and radial oscillations; the same framework was extended to tidal deformability~\cite{CarvalhoTidal2026}. Sahoo et al.~\cite{Sahoo2025} used a single-fluid equation of state with a Higgs-portal coupling, and Nunes et al.~\cite{Nunes2026} studied hot white dwarfs with a nondegenerate dark envelope, which enlarges the radius. These models differ from the independently equilibrated, gravitationally coupled degenerate fluids adopted here. On the data side, Raddi et al.~\cite{Raddi2025} measured masses and radii of 50 hydrogen-atmosphere white dwarfs in common-proper-motion systems from gravitational redshifts, spectroscopy, Gaia parallaxes and photometry. Their masses span about $0.38$--$1.3\,\Msun$ and do not assume a theoretical mass-radius relation.

Bayesian methods are established in white-dwarf characterization and population inference~\cite{Mortlock2009,Si2017,Widmark2019,McGill2023}. Mourelle et al.~\cite{Mourelle2026} used Bayesian model selection on white-dwarf masses and radii to constrain an ultralight bosonic component. For neutron stars, Bayesian sampling~\cite{Chimanski2023}, unsupervised learning~\cite{LobatoML2022,LobatoCluster2022} and physics-informed Bayesian neural networks~\cite{Baker2026} have been used to infer the equation of state from mass-radius data. We are not aware of such an analysis for a degenerate fermionic fluid, whose equation of state directly sets the stellar compactness. We address the question: given the present white-dwarf mass-radius data, can a Bayesian analysis test whether white dwarfs contain fermionic dark matter, and how much is allowed?

Two scales frame the answer. The first is capture. In the geometric limit, with gravitational focusing, the mass capture rate is
\begin{equation}
\dot M_\chi\simeq\pi R^2\rho_\chi\bar v\left(1+\frac{v_{\rm esc}^2}{\bar v^2}\right),
\label{eq:capture}
\end{equation}
where $R$ is the stellar radius, $v_{\rm esc}$ is the surface escape velocity, and $\rho_\chi$ and $\bar v$ are the ambient dark-matter density and velocity dispersion~\cite{Graham2018,Acevedo2024}. This is an upper bound for any cross section. For a $0.6\,\Msun$ white dwarf ($R\simeq8800\,{\rm km}$, $v_{\rm esc}\simeq4.3\times10^{3}\,{\rm km\,s^{-1}}$) in the solar neighborhood ($\rho_\chi\simeq0.4\,{\rm GeV\,cm^{-3}}$, $\bar v\simeq220\,{\rm km\,s^{-1}}$), it gives $\dot M_\chi\simeq1.4\times10^{4}\,{\rm g\,s^{-1}}$. Over $10\,{\rm Gyr}$, without annihilation or evaporation, the dark-matter fraction of the total stellar mass $M$ reaches
\begin{equation}
\rchi\equiv\frac{M_\chi}{M}\simeq4\times10^{-12},
\label{eq:capture-estimate}
\end{equation}
where $M_\chi$ is the accumulated dark-matter mass.
Gravity alone cannot bind an unbound particle, so this is a ceiling on capture, not a prediction of the gravity-only model. It lies about nine orders of magnitude below the fractions that radii can test ($\rchi\sim10^{-2}$), and a $10^{5}$ enhancement of $\rho_\chi$ does not close the gap. The test therefore does not probe steady-state capture. It bounds the dark fraction a white dwarf can contain while matching its observed radius, independently of how the dark matter was acquired, for example at formation or through dissipative dark-sector processes that we do not model.

The second scale is structural. At fixed dark-particle mass $\mchi$ and stellar mass $M$, our adopted equilibrium domain extends only up to a largest dark fraction $f_\chi^{\max}(\mchi,M)$, set by the $^{16}$O electron-capture cutoff of the ordinary-matter equation of state or by the scan endpoint; radial stability holds throughout this domain. It ranges from $\sim10^{-3}$ at $10\,{\rm GeV}$ to nearly unity below $0.3\,{\rm GeV}$. A fixed-interval prior on $\rchi$ would put weight outside this domain over much of the $\mchi$ range, so we infer the ceiling-relative fraction $u=\rchi/f_\chi^{\max}$.

To make the inference tractable, we solve the two-fluid equations once on a grid and interpolate the relative radius change inside the likelihood, reducing the analysis to a low-dimensional integration. The paper is organized as follows. In Sec.~\ref{sec:model} we present the relativistic two-fluid white-dwarf model and equations of state. Section~\ref{sec:numerical} describes the equilibrium grid, radial stability, and the dark-fraction ceiling set by the $^{16}$O electron-capture cutoff. Section~\ref{sec:data} introduces the white-dwarf observational sample. In Secs.~\ref{sec:bayes} and~\ref{sec:modelcomparison} we transfer the cold two-fluid radius ratios onto finite-temperature reference radii, formulate the ceiling-relative Bayesian likelihood, and set up the model comparison. Section~\ref{sec:results} presents the upper limits and Bayes factor, Sec.~\ref{sec:discussion} discusses the physical interpretation and modeling assumptions (with detailed sensitivity tests, including dynamical and eclipsing white-dwarf samples, in Appendix~\ref{sec:systematics}), and Sec.~\ref{sec:conclusions} summarizes our conclusions.

\section{Two-fluid white-dwarf model}
\label{sec:model}

\subsection{General-relativistic equilibrium}

We assume that normal matter and dark matter interact only through gravity. The spacetime is taken to be static and spherically symmetric,
\begin{equation}
 ds^2=e^{\nu(r)}c^2dt^2-\left(1-\frac{2Gm(r)}{c^2r}\right)^{-1}dr^2-r^2d\Omega^2,
\end{equation}
where
\begin{equation}
 m(r)=m_{\rm NM}(r)+m_\chi(r)
\end{equation}
is the total gravitational mass enclosed within areal radius $r$. We use the signature $(+,-,-,-)$ and set $\nu(\infty)=0$.

With no exchange of energy or momentum between the fluids, their stress tensors obey $\nabla_\mu T_j^{\mu\nu}=0$ separately. Each fluid satisfies its own hydrostatic-equilibrium equation,
\begin{equation}
\frac{dP_j}{dr}
=-\frac{G}{c^2}
\frac{[\epsilon_j+P_j][m(r)+4\pi r^3P/c^2]}
{r^2[1-2Gm(r)/(c^2r)]},
\label{eq:tov-two-fluid}
\end{equation}
where $j={\rm NM},\chi$ and
\begin{equation}
 P=P_{\rm NM}+P_\chi,
 \qquad
 \epsilon=\epsilon_{\rm NM}+\epsilon_\chi.
\end{equation}
The metric potential satisfies
\begin{equation}
\frac{d\nu}{dr}=\frac{2G}{c^2}
\frac{m(r)+4\pi r^3P/c^2}{r^2[1-2Gm(r)/(c^2r)]},
\label{eq:lapse-equation}
\end{equation}
so that $dP_j/dr=-(\epsilon_j+P_j)(d\nu/dr)/2$. The energy densities $\epsilon_j$ include the rest-mass energy. The mass of each fluid follows from
\begin{equation}
\frac{dm_j}{dr}=\frac{4\pi r^2}{c^2}\epsilon_j,
\label{eq:mass-equation}
\end{equation}
with $m_{\rm NM}(0)=m_\chi(0)=0$ and given central pressures $P_{\rm NM,c}$ and $P_{\chi,c}$. Each fluid has its own surface, $P_{\rm NM}(R_{\rm NM})=0$ and $P_\chi(R_\chi)=0$. The total $M=M_{\rm NM}+M_\chi$ is the gravitational mass seen from outside both surfaces; the two component masses are not separately measurable.

The photometric radius and the gravitational redshift both come from the photosphere, which is made of ordinary matter. The observable radius is therefore
\begin{equation}
R\equiv R_{\rm NM},
\label{eq:observable-radius}
\end{equation}
not $\max(R_{\rm NM},R_\chi)$. For an isolated degenerate dark gas, $R_\chi\simeq15\,{\rm km}\,(M_\chi/\Msun)^{-1/3}(m_n/m_\chi)^{8/3}$ would exceed $R_{\rm NM}$ for light particles. In our coupled equilibrium solutions, however, $R_\chi<R_{\rm NM}$ at every grid node with $\rchi\le0.22$, which contains the region of appreciable posterior weight. Where the ceiling is set by the density cutoff (472 of the 959 cells, and all $m_\chi\gtrsim0.5\,{\rm GeV}$), the dark component stays inside the photosphere up to the ceiling, with $R_\chi/R_{\rm NM}\le0.45$. Only for $m_\chi\le0.32\,{\rm GeV}$ and $\rchi\gtrsim0.25$ does a dark halo extend beyond it, up to $R_\chi/R_{\rm NM}=2.6$ at $\rchi=0.99$.

When $R_\chi<R_{\rm NM}$, the exterior of the photosphere is vacuum Schwarzschild with total mass $M=M_{\rm NM}+M_\chi$, and the photospheric redshift is
\begin{equation}
1+z=\left(1-\frac{2GM}{R_{\rm NM}c^2}\right)^{-1/2},\qquad
\vgr\equiv cz\simeq\frac{GM}{R_{\rm NM}c}.
\label{eq:vgr-total-mass}
\end{equation}
The weak-field form differs from the exact one by at most $9\times10^{-4}$ in the sample, which is negligible. For configurations with a dark halo, we integrate the lapse through the exterior shell, match it to Schwarzschild at the outermost surface, and multiply the weak-field prediction by $\rho_z=z_{\rm shell}/z_{\rm Schw}$. With or without this correction, the halo region carries negligible posterior weight at $0.1$--$0.316\,{\rm GeV}$, because of the joint radius and redshift fit, and the primary-sample limits and Bayes factor are unchanged at the quoted precision.

\subsection{Equations of state and dark-matter fraction}
\label{sec:model:wd}

Both fluids are cold, ideal, degenerate Fermi gases with spin degeneracy $g=2$: the electrons of the ordinary matter ($f=e$) and the dark particles ($f=\chi$). With $x_f=k_{F,f}/(m_fc)$, the pressure, energy density and number density are
\begin{align}
P_f&=\frac{m_f^4c^5}{24\pi^2\hbar^3}\left[x_f(2x_f^2-3)\sqrt{1+x_f^2}+3\sinh^{-1}x_f\right],
\label{eq:fermi-pressure}\\
\epsilon_f&=\frac{m_f^4c^5}{8\pi^2\hbar^3}\left[x_f(2x_f^2+1)\sqrt{1+x_f^2}-\sinh^{-1}x_f\right],
\label{eq:fermi-energy}\\
n_f&=\frac{(m_fcx_f)^3}{3\pi^2\hbar^3}.
\label{eq:fermi-number}
\end{align}
The energy density includes the rest mass.

For the ordinary matter, the ions add rest-mass energy but negligible pressure, so $P_{\rm NM}=P_e$ and $\epsilon_{\rm NM}=\epsilon_e+\mu_em_uc^2n_e$, with $m_u$ the atomic mass unit and $\mu_e=2$ for a carbon-oxygen white dwarf. The cold model omits finite-temperature, Coulomb, crystallization, rotation and magnetic corrections; finite temperature and the envelope enter through the finite-temperature reference radius used in the likelihood.

For the dark matter, $P_\chi=P_f$ and $\epsilon_\chi=\epsilon_f$ with $f=\chi$. The particles are assumed long-lived, with negligible annihilation or decay on stellar timescales. We consider
\begin{equation}
0.1\leq \frac{m_\chi}{\mathrm{GeV}}\leq10,
\label{eq:mass-range}
\end{equation}
the range of recent two-fluid white-dwarf calculations~\cite{Carvalho2025}. The cold equation of state requires $k_BT_\chi\ll E_{F,\chi}=m_\chi c^2(\sqrt{1+x_\chi^2}-1)$; for $m_\chi c^2=0.1\,{\rm GeV}$ and $x_\chi=0.01$, $E_{F,\chi}/k_B=5.80\times10^7\,{\rm K}$. Because the fluids couple only through gravity, the stellar temperature does not fix $T_\chi$. For one finite-entropy dark adiabat (degeneracy parameter $\eta=10$), at $0.6\,\Msun$, $m_\chi=0.1$ and $0.316\,{\rm GeV}$ and $\rchi=10^{-3}$ and $10^{-2}$, the radius changes by at most $85\times10^{-6}$.

We infer the dark-matter mass fraction $\rchi$ [Eq.~\eqref{eq:capture-estimate}]; Ref.~\cite{CarvalhoTidal2026} instead uses ${\rm MF}=M_\chi/M_{\rm NM}=\rchi/(1-\rchi)$ and studies ${\rm MF}\le0.08$, i.e.\ $\rchi\le0.074$. We use no fixed interval: the allowed range at each $(\mchi,M)$ is $\rchi\le f_\chi^{\max}(\mchi,M)$, which can be larger or smaller than $0.074$.

\section{Numerical construction of the stellar model}
\label{sec:numerical}

We solve the two-fluid equations once on a grid in $(\mchi,M,\rchi)$ and interpolate the radius during the inference.

\subsection{Equilibrium grid}

At fixed $\mchi$ and total mass $M$, the equilibria form one sequence that starts at the pure ordinary-matter star and gains dark matter. We follow it in steps of $\ln\rchi$. At each step, Newton's method finds the central Fermi momenta $(x_{e,c},x_{\chi,c})$ that give the required $M$ and $\rchi$, and Eqs.~(\ref{eq:tov-two-fluid})--(\ref{eq:mass-equation}) give $R_{\rm NM}$ and $R_\chi$. We use $\rchi$ rather than $x_{\chi,c}$ as the sequence parameter because, for light particles, the sequence folds back in $x_{\chi,c}$.

Two grids, joined at $\mchi=10^{-1/2}\,{\rm GeV}$, cover $0.1$--$10\,{\rm GeV}$ with $13$ and $10$ particle masses and $53$ and $27$ stellar masses in $0.35$--$1.41\,\Msun$, below the maximum mass $1.4155\,\Msun$ of the pure ordinary-matter star. Each sequence is resampled on $136$ values of $u=\rchi/f_\chi^{\max}$, denser at small $u$. We tabulate the relative radius change
\begin{equation}
\widehat R(M,m_\chi,u)\equiv\frac{R_{\rm NM}(M,m_\chi,u)}{R_{\rm NM}(M,m_\chi,0)},
\label{eq:surrogate}
\end{equation}
which enters the likelihood, and interpolate it trilinearly in $(\log_{10}m_\chi,M,u)$.

\subsection{Radial stability and the dark-fraction ceiling}
\label{sec:numerical:stability}

Each equilibrium has conserved particle numbers
\begin{equation}
N_i=4\pi\int n_i\left(1-\frac{2Gm}{c^2r}\right)^{-1/2}r^2\,dr,\qquad i=e,\chi,
\label{eq:particle-number}
\end{equation}
with $n_i\propto x_i^3$. A two-fluid star is radially stable if it is connected to the empty star through configurations with~\cite{Henriques1990,Hippert2023,Caballero2024}
\begin{equation}
\mathcal D\equiv\det\frac{\partial(N_e,N_\chi)}{\partial(x_{e,c},x_{\chi,c})}>0.
\label{eq:stability-criterion}
\end{equation}
We evaluate $\mathcal D$ at every grid point. This criterion differs from the single-fluid condition $dM/dx_{e,c}>0$: at $\mchi=0.1\,{\rm GeV}$ and $M=0.6\,\Msun$ the latter would end the sequence at $\rchi=0.18$, although $\mathcal D>0$ up to $\rchi=0.99$.

A sequence ends at the first of four conditions: (i) $x_{e,c}$ reaches $x_{e,c}^{\rm max}=21.85$; (ii) $\mathcal D\le0$; (iii) no further equilibrium is found; (iv) $\rchi$ reaches $0.99$. Condition (i) is the onset of electron capture on $^{16}$O, at the pressure $P_\beta=2.73\times10^{28}\,{\rm dyn\,cm^{-2}}$~\cite{Chamel2023,Chamel2016}, or $\rho_c=2.0\times10^{10}\,{\rm g\,cm^{-3}}$ in our $\mu_e=2$ electron gas. Our equation of state does not include electron capture, so condition (i) is a validity limit of the equation of state, not a stability boundary. Carbon captures electrons only at higher density~\cite{Chamel2023}. The cutoff also ignores pycnonuclear burning, which can change the core composition near the cap~\cite{ChamelFantina2015}. Condition (iv) is a convention; the scan says nothing about configurations beyond it. In the sensitivity analysis we also repeat the calculation with $x_{e,c}^{\rm max}=22.8$, the maximum-mass point of the pure ordinary-matter star, and with $x_{e,c}^{\rm max}=50$.

Of the 959 sequences, 472 end at condition (i) and 487 at condition (iv); conditions (ii) and (iii) never occur. Every star in the inference is therefore radially stable, and the ceiling $f_\chi^{\max}(m_\chi,M)$ is the value of $\rchi$ where the sequence ends.

\begin{figure}[t]
\IfFileExists{fig0_fchi_ceiling.pdf}{\includegraphics[width=\columnwidth]{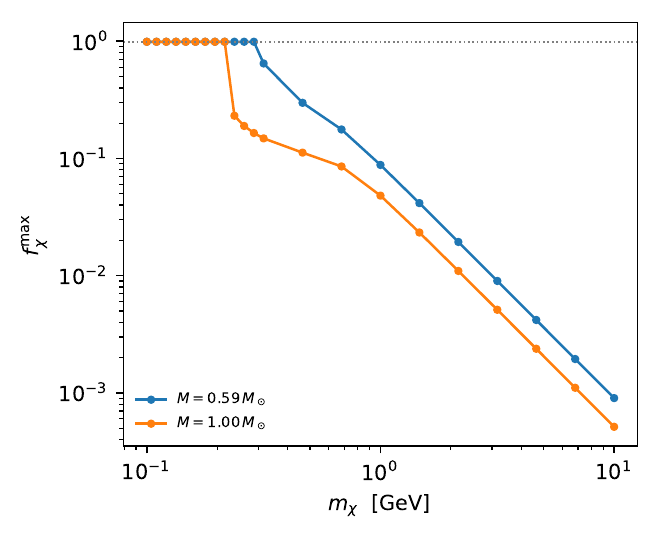}}{\fbox{\parbox{0.92\columnwidth}{\centering Placeholder for Fig.~\ref{fig:ceiling}: dark-fraction ceiling.}}}
\caption{The dark-fraction ceiling $f_\chi^{\max}(m_\chi,M)$ at fixed $M\approx0.59$ and $1.00\,\Msun$. Below $m_\chi\simeq0.22$--$0.29\,{\rm GeV}$ the dark component can carry nearly the whole mass and the sequence is stopped at $\rchi=0.99$ (dotted line). Above it the ceiling is set by the onset of electron capture on $^{16}$O [condition (i)] and falls as $m_\chi^{-2}$. The change between the two regimes is abrupt in $m_\chi$ and $M$.}
\label{fig:ceiling}
\end{figure}

The ceiling has two regimes (Fig.~\ref{fig:ceiling}); at $0.6\,\Msun$ the transition lies between $0.251$ and $0.316\,{\rm GeV}$. For light particles the dark component can carry nearly the whole mass, and the dark cloud extends beyond the photosphere above $\rchi\simeq0.25$. For heavier particles the dark core compresses the ordinary matter until its central electrons reach the capture threshold. At the ceiling the dark core has $x_{\chi,c}\simeq0.08$, so its mass scales as $\mchi^{-2}$; between $1$ and $10\,{\rm GeV}$ the ceiling at $0.6\,\Msun$ falls from $f_\chi^{\max}=0.087$ to $8.9\times10^{-4}$.

\subsection{Interpolation accuracy and inference grids}
\label{sec:numerical:accuracy}

We compare the interpolant with fresh solutions at fixed physical dark fraction. The radius change $1-\widehat R$ agrees to a median of $0.5$--$2.3\%$ over $10^{-3}\le u\le1$, with largest errors of $10$--$20\%$ for $u\le0.3$ and about $40\%$ near the ceiling. The interpolated ceiling is less accurate: its median error is $6.9\%$, but it reaches tens of percent, and $348\%$ in one cell, at $\mchi=0.18$--$0.39\,{\rm GeV}$, where the ceiling changes by up to an order of magnitude within one grid cell. This error changes which $\rchi$ a given $u$ represents, not the radius response at fixed $\rchi$. Limits in $0.25$--$0.5\,{\rm GeV}$ are therefore the least accurate, and we test them against a direct, uninterpolated calculation.

Posteriors, credible limits and evidences are integrated with the trapezoid rule. At fixed calibration we use $21$ nodes in $\log_{10}(\mchi/{\rm GeV})\in[-1,1]$, $2001$ in $u\in[0,1]$ and $41$ in $\sigma_{\rm int}\in[10^{-4},0.08]$, and $129$ latent-mass nodes per star in $[0.35,1.30]\,\Msun$. The calibration-marginalized results add $19$ values of $\delta_R\in[-0.03,0.06]$, $17$ of $\delta_v\in[-5,3]\,{\rm km\,s^{-1}}$ and $21$ of $q\in[0,1]$, with $21$ scatter nodes.

\section{Observational data}
\label{sec:data}

Our primary data set is the sample of 50 hydrogen-atmosphere white dwarfs analyzed by Raddi et al.~\cite{Raddi2025}, taken from the CDS/VizieR table associated with that work (catalog J/A+A/695/A131, photometric table). The study combines high-resolution H$\alpha$/H$\beta$ spectroscopy, gravitational-redshift measurements, Gaia parallaxes, and Bayesian photometric modeling to infer empirical radii and masses without assuming the theoretical WD mass-radius relation being tested. Raddi et al.\ quote masses of about $0.38$--$1.3\,\Msun$; our baseline sample spans $0.51$--$1.31\,\Msun$. Independence from an evolutionary mass-radius relation does not imply independence from atmosphere models or source priors. The catalog radii and temperatures are posterior summaries from a joint fit that includes the gravitational-redshift likelihood and synthetic hydrogen-atmosphere fluxes depending on $g=GM/R^2$ \cite{Raddi2025}.

For each star $i$ the catalog publishes individually the effective temperature $T_{{\rm eff},i}$, the photometric radius $R_i^{\rm obs}$, the gravitational-redshift velocity $v_{{\rm gr},i}^{\rm obs}$ and its uncertainty $\sigma_{v_{\rm gr},i}$, a mass $M_i^{\rm obs}$ derived from $v_{{\rm gr},i}^{\rm obs}$ and $R_i^{\rm obs}$ together with its uncertainty $\sigma_{M_i}$, and the posterior mass-radius correlation coefficient $\rho(M,R)_i$ from the joint source fit, ranging from $-0.05$ to $0.87$ across the $45$ baseline stars. Raddi et al.\ report two gravitational-redshift solutions for $\vgr$, obtained from white-dwarf radial velocities measured using H$\alpha$+H$\beta$ [$v({\rm H}\alpha+{\rm H}\beta)_{\rm WD}$] and using H$\alpha$ alone [$v({\rm H}\alpha)_{\rm WD}$], each averaged across their line-fitting methods. Our baseline uses the H$\alpha$+H$\beta$ redshifts, and we also test the H$\alpha$-only redshifts and zero-point shifts in the sensitivity analysis. No individual radius uncertainty $\sigma_{R_i}$ is published; the catalog states only that it is typically $2$--$3\%$. The observational information used in the baseline likelihood is therefore
\begin{equation}
D_i=\left(v_{{\rm gr},i}^{\rm obs},R_i^{\rm obs},T_{{\rm eff},i},\sigma_{v_{\rm gr},i},\sigma_{R_i}\right),
\end{equation}
and the full data set is
\begin{equation}
D=\{D_i\}_{i=1}^{N},\qquad N=45.
\end{equation}

Two of the 50 stars appear as two catalog entries each, under alternate reduction choices: the magnetic white dwarf 1426$-$5716 (convective versus radiative atmosphere models) and 1544$-$377 (its original SPY-survey spectrum versus a more recent re-observation). One entry per star enters the likelihood, to avoid weighting a single star twice: for 1544$-$377 we keep the reobserved spectrum, which Raddi et al.\ treat as primary. 1426$-$5716 is excluded from the baseline as a magnetic white dwarf.

The baseline sample used throughout this work is further restricted from these 50 objects to $N=45$. The magnetic white dwarf 1426$-$5716 is excluded, because Zeeman splitting and shifts bias the line-core redshift and the magnetic atmosphere changes the photometric radius; its two reductions differ in radius by about $4\%$. WD\,1147+255 is also excluded: Raddi et al.\ themselves describe its derived mass ($\simeq2.5\,\Msun$) as unrealistically large and attribute it to an unreliable companion radial velocity, likely from an unresolved binary or an active star, rather than to the white dwarf itself. The remaining three objects are removed by a conservative mass cut, $M\ge0.5\,\Msun$, adopted because low-mass white dwarfs are more likely to have helium-dominated cores or non-standard evolutionary histories that the representative carbon-oxygen equation of state does not describe. The sensitivity of the results to all three selection choices (retaining 1426$-$5716, reinstating WD\,1147+255, and relaxing or tightening the mass cut) is quantified in the sensitivity analysis.

\section{Bayesian framework}
\label{sec:bayes}

\subsection{Parameters}

The minimal dark-matter model contains
\begin{equation}
\theta_{\rm DM}=\{m_\chi,\rchi\}.
\end{equation}
We also introduce a dimensionless intrinsic radius-scatter parameter $\sigma_{\rm int}$, the fractional scatter of the physical radius about the model radius, to represent residual uncertainties in ordinary white-dwarf physics. Thus,
\begin{equation}
\theta=\{m_\chi,\rchi,\sigma_{\rm int}\}.
\end{equation}
The headline result also marginalizes three calibration parameters shared by all stars, $\delta_R$, $\delta_v$ and $q$, defined below.

\subsection{Priors}
\label{sec:bayes:priors}

We use a logarithmically uniform prior for the fermion mass,
\begin{equation}
\pi(m_\chi)\propto\frac{1}{m_\chi},
\end{equation}
with the range given in Eq.~(\ref{eq:mass-range}), equivalently
\begin{equation}
\log_{10}(m_\chi/\mathrm{GeV})\sim \mathcal U(-1,1).
\end{equation}

We adopt a domain-dependent prior for the dark-matter fraction. For each $(m_\chi,M)$ pair we restrict the dark fraction to
\begin{equation}
0\leq\rchi\leq f_\chi^{\max}(m_\chi,M),
\label{eq:fchi-max-def}
\end{equation}
where $f_\chi^{\max}(m_\chi,M)$ is obtained from the equilibrium grid. It is the largest fraction reached by a sequence of radially stable configurations, Eq.~(\ref{eq:stability-criterion}), that keeps the central electron Fermi momentum below the adopted $^{16}$O electron-capture threshold, $x_{e,c}^{\rm max}=21.85$, or $0.99$ where the sequence reaches that value first. A flat prior on a fixed interval such as $\rchi\in[0,0.08]$ would put most of its volume outside this domain above $m_\chi\sim2\,{\rm GeV}$, where $f_\chi^{\max}<0.02$ at $M=0.6\,\Msun$.

We therefore reparametrize the dark-matter content as
\begin{equation}
u\equiv\frac{\rchi}{f_\chi^{\max}(m_\chi,M)}\in[0,1],
\label{eq:u-def}
\end{equation}
and take the prior to be flat in $u$,
\begin{equation}
u\sim\mathcal U(0,1),
\label{eq:u-prior}
\end{equation}
independent of $m_\chi$. This confines the prior support to the adopted equilibrium domain for every $m_\chi$ in Eq.~(\ref{eq:mass-range}), fixes the physical-fraction prior volume entering the Bayes factor, and reduces to the standard-model boundary $u=0\Leftrightarrow\rchi=0$ for every $m_\chi$. In what follows, $\rchi$ is understood as shorthand for $\rchi=u\,f_\chi^{\max}(m_\chi,M)$. A value of $u$ common to all stars is a population ansatz, not the outcome of a specified accumulation mechanism: it places every star at the same relative position within its own admissible range. Common-physical-fraction and zero-inflated alternatives are tested in the sensitivity analysis.

The intrinsic radius scatter is assigned a half-normal prior,
\begin{equation}
\sigma_{\rm int}\sim{\rm HalfNormal}(\sigma_0),
\end{equation}
with $\sigma_0=0.02$ in the baseline, varied in the sensitivity analysis.

Three calibration parameters, shared by all stars, enter the headline result. A coherent offset $\delta_R$ multiplies every reference radius by $1+\delta_R$, with $\delta_R\sim\mathcal N(0,0.01^2)$, a width comparable to the radius differences between cooling-model families. A zero point $\delta_v$ is added to every measured redshift, with $\delta_v\sim\mathcal N(0,(1\,{\rm km\,s^{-1}})^2)$. The hydrogen-envelope mass of each star is unknown, so each star's likelihood is the mixture
\begin{equation}
\mathcal L_i=(1-q)\,\mathcal L_i^{\rm thick}+q\,\mathcal L_i^{\rm thin},
\label{eq:envelope-mixture}
\end{equation}
where $\mathcal L_i^{\rm thick}$ and $\mathcal L_i^{\rm thin}$ use thick- and thin-hydrogen reference tracks~\cite{Bedard2020}, and $q\sim\mathcal U(0,1)$ is the population fraction of thin envelopes. Results labeled \emph{fixed calibration} set $\delta_R=\delta_v=0$ and $q=0$.

\subsection{Likelihood}

For each white dwarf the true mass $M_i^{\rm true}$ is treated as a latent variable. We adopt the normalized prior $\pi_M(M_i^{\rm true})=(0.95\,\Msun)^{-1}$ for $M_i^{\rm true}\in[0.35,1.30]\,\Msun$ and zero elsewhere, common to all stars, and marginalize it numerically on the latent-mass grid. This truncates each star's latent-mass support to the shared domain of the structural and finite-temperature reference models, including for objects whose observational mass uncertainty extends beyond it.

\subsubsection{Reference-model ratio construction}
\label{sec:bayes:ratio}

The zero-temperature EOS does not reproduce real white-dwarf radii. At the catalog masses and temperatures of the baseline sample, the finite-temperature reference radius introduced below lies between $6.4\%$ below and $16.2\%$ above the cold radius, and exceeds it for $37$ of the $45$ stars, mainly because finite temperature and the hydrogen envelope inflate the star. These offsets are comparable to, or larger than, the dark-matter effect itself. Using the two-fluid grid directly for $\rth$ would therefore attribute an ordinary systematic to dark matter. We instead use the two-fluid calculation only for the \emph{relative} change in radius that dark matter induces, and apply that ratio to a modern, zero-dark-matter reference radius evaluated at the star's own measured effective temperature,
\begin{equation}
\begin{split}
\rth&\!\left(M_i^{\rm true},T_{{\rm eff},i},m_\chi,\rchi\right)\\
&=
R_{\rm ref}\!\left(M_i^{\rm true},T_{{\rm eff},i}\right)
\times
\frac{\widehat R(M_i^{\rm true},m_\chi,\rchi)}{\widehat R(M_i^{\rm true},m_\chi,0)},
\end{split}
\label{eq:radius-ratio-construction}
\end{equation}
where $\widehat R$ is the two-fluid interpolant of Eq.~(\ref{eq:surrogate}) and $R_{\rm ref}(M,T_{\rm eff})$ is interpolated from thick-hydrogen-envelope, homogeneous carbon-oxygen-core evolutionary tracks \cite{Bedard2020}, with $T_{{\rm eff},i}$ held fixed at its measured value. The interpolant $\widehat R$ is itself a ratio of two cold two-fluid radii at the same $(M,m_\chi)$, Eq.~(\ref{eq:surrogate}), so its zero-dark-matter normalization removes the absolute cold radius from the construction. The remaining cold dark-matter response comes from the two-fluid grid; transferring it to a warm star does not cancel a possible error in that response. This assumes that the dark-matter response of a warm star is close to that of a cold one, an assumption we test directly with a finite-temperature two-fluid check. By Eq.~(\ref{eq:surrogate}), $\widehat R(M,m_\chi,0)=1$ identically, so the denominator in Eq.~(\ref{eq:radius-ratio-construction}) is unity and $\rth\to R_{\rm ref}(M,T_{\rm eff})$ as $\rchi\to0$.

Raddi et al.\ do not report a per-star radius uncertainty $\sigma_{R_i}$; their Appendix~G states only that ``the uncertainties on $R$ are typically of the order of $2$--$3\%$.'' In the absence of a published individual value we adopt a uniform fractional uncertainty $\sigma_{R_i}/R_i^{\rm obs}=2.5\%$ for every star, the midpoint of the quoted range.

\subsubsection{Likelihood on \texorpdfstring{$(\vgr,R)$}{(vgr, R)}}

The reported stellar mass is not an independent observable. Raddi et al.\ measure the gravitational-redshift velocity, Eq.~(\ref{eq:vgr-total-mass}),
\begin{equation}
v_{{\rm gr},i}=\frac{GM_i^{\rm true}}{R_i^{\rm true}c},
\label{eq:vgr-def}
\end{equation}
from the H$\alpha$/H$\beta$ line-core radial velocities after subtracting the estimated systemic velocity and applying the source corrections. The catalog mass and radius are joint posterior estimates, so they cannot be treated as independent measurements. We instead use the measured redshift and the catalog radius in a compressed likelihood. This avoids treating the derived mass as an additional independent datum, but it does not establish independence of the retained quantities: the source radius fit itself includes the redshift likelihood and atmosphere-model dependence through $g=GM/R^2$ \cite{Raddi2025}. The published mass-radius correlation is a posterior correlation, rather than the measurement-error covariance needed to reconstruct the likelihood in $(v_{\rm gr},R)$. With individual radius uncertainties and the relevant source likelihood or joint samples unavailable in the inputs used here, we adopt independent Gaussian measurement errors as an approximation. Both quantities refer to the same photosphere, so each star has a single latent physical radius, $R_i^{\rm true}=R_{{\rm th},i}(1+\epsilon_i)$, where $\epsilon_i\sim\mathcal N(0,\sigma_{\rm int}^2)$ represents intrinsic fractional scatter. Under the adopted measurement-error approximation, conditioned on $M_i^{\rm true}$ and $\epsilon_i$,
\begin{align}
p(R_i^{\rm obs}|M_i^{\rm true},\epsilon_i,\theta)
&=\mathcal N\!\left[R_i^{\rm obs};R_i^{\rm true},\sigma_{R_i}\right],
\label{eq:radius-likelihood}\\
p(v_{{\rm gr},i}^{\rm obs}|M_i^{\rm true},\epsilon_i,\theta)
&=\mathcal N\!\left[v_{{\rm gr},i}^{\rm obs};\frac{GM_i^{\rm true}}{R_i^{\rm true}c},\sigma_{v_{\rm gr},i}\right],
\label{eq:vgr-likelihood}
\end{align}
so that
\begin{equation}
\begin{split}
\mathcal L_i(\theta)=
\int dM_i^{\rm true}\int d\epsilon_i\,
&\pi_M(M_i^{\rm true})\mathcal N(\epsilon_i;0,\sigma_{\rm int})\\
&\times p(R_i^{\rm obs}|M_i^{\rm true},\epsilon_i,\theta)\\
&\times p(v_{{\rm gr},i}^{\rm obs}|M_i^{\rm true},\epsilon_i,\theta),
\end{split}
\label{eq:individual-likelihood}
\end{equation}
and the total likelihood is the product over stars,
\begin{equation}
\mathcal L(D|\theta)=\prod_{i=1}^{N}\mathcal L_i(\theta).
\label{eq:full-likelihood}
\end{equation}
This is the baseline construction for the present sample, for which $v_{{\rm gr},i}$ is published for all $45$ baseline stars. To first order in $\sigma_{\rm int}$, the integral over $\epsilon_i$ is a bivariate Gaussian in the residuals $\Delta R=R_i^{\rm obs}-R_{{\rm th},i}$ and $\Delta v=v_{{\rm gr},i}^{\rm obs}-v_{{\rm th},i}$, with $v_{{\rm th},i}=GM_i^{\rm true}/(R_{{\rm th},i}c)$ and covariance
\begin{equation}
\Sigma_i=
\begin{pmatrix}
\sigma_{R_i}^2+\varsigma_i^2 & -a_i\varsigma_i^2\\
-a_i\varsigma_i^2 & \sigma_{v_{\rm gr},i}^2+a_i^2\varsigma_i^2
\end{pmatrix},
\label{eq:shared-covariance}
\end{equation}
where $\varsigma_i\equiv\sigma_{\rm int}R_{{\rm th},i}$ and $a_i\equiv v_{{\rm th},i}/R_{{\rm th},i}$.
A radius scatter therefore moves the photometric radius and the redshift coherently, with opposite signs: a star that is physically larger than modeled has a lower redshift. The dark-matter response enters through $R_{{\rm th},i}$ and is a mean shift common to all stars, in contrast to the zero-mean scatter. We also compare this construction with one in which the scatter acts on the photometric radius only.

The posterior is $p(\theta|D)=\mathcal L(D|\theta)\pi(\theta)/Z$, with evidence $Z$. Because the parameter space has at most six shared dimensions, we compute posteriors, $95\%$ upper credible limits $f_\chi^{95\%}(m_\chi)$ and evidences by direct quadrature on the inference grids.

\section{Model comparison}
\label{sec:modelcomparison}

The null hypothesis is the standard white-dwarf model,
\begin{equation}
\mathcal M_0:\qquad \rchi=0,
\end{equation}
while the alternative model is the full two-parameter dark-matter model,
\begin{equation}
\mathcal M_1:\qquad \rchi\geq0.
\end{equation}
In the $(m_\chi,u)$ parametrization of Eq.~(\ref{eq:u-def}), $\mathcal M_0$ corresponds to the boundary $u=0$, reached at \emph{every} value of $m_\chi$, since $\rchi=u\,f_\chi^{\max}(m_\chi,M)$ vanishes there regardless of the ceiling. Equivalently, $m_\chi$ is unidentified under $\mathcal M_0$: the likelihood does not depend on it once $\rchi=0$.

By definition,
\begin{equation}
B_{10}=\frac{Z_1}{Z_0},
\qquad
Z_k=\int d\theta\,\mathcal L(D|\theta)\,\pi(\theta|\mathcal M_k),
\label{eq:bayes-factor}
\end{equation}
which in general requires two separate evidence integrals. Because $\mathcal M_0$ is nested inside $\mathcal M_1$ at $u=0$, however, $B_{10}$ can instead be read off directly from the posterior of $\mathcal M_1$ alone via the Savage--Dickey density ratio,
\begin{equation}
B_{01}=\frac{p(u=0|D)}{\pi(u=0)},
\qquad
B_{10}=\frac{1}{B_{01}},
\label{eq:savage-dickey}
\end{equation}
where
\begin{equation}
p(u=0|D)=\int dm_\chi\,p(u=0,m_\chi|D)
\end{equation}
is the marginal posterior density of $u$ at the model boundary, obtained by marginalizing the joint posterior over $m_\chi$ at fixed $u=0$, and $\pi(u=0)=1$ is the flat prior density of Eq.~(\ref{eq:u-prior}) there (a prior that is flat in $u$ at every $m_\chi$ remains flat in $u$ after marginalizing over $m_\chi$, so no separate normalization is needed). Marginalizing over $m_\chi$ in the numerator is exactly the correct treatment of $m_\chi$ as an unidentified nuisance parameter under $\mathcal M_0$.

At fixed calibration we use Eq.~(\ref{eq:savage-dickey}), which needs only the posterior already computed and shows the dependence on the prior density at $u=0$ explicitly. With $\delta_R$, $\delta_v$ and $q$ marginalized, we instead integrate both evidences directly, with the same calibration priors under both models. In both cases $B_{10}$ depends on the prior volume assigned to $u$; a weak preference for $\mathcal M_0$ is the expected outcome when the data do not require the extra parameter, and it is not an exclusion.

\section{Results}
\label{sec:results}

\subsection{Mass-radius sequences}

We calculate the standard mass-radius sequence at $u=0$ ($\rchi=0$) and DMWD sequences for representative fermion masses on our grid,
\begin{equation}
m_\chi=0.100,\ 0.316,\ 1.00,\ 3.16,\ 10.0\ \mathrm{GeV},
\end{equation}
and representative values of the reparametrized dark fraction (Eq.~\ref{eq:u-def}),
\begin{equation}
u=0,\ 0.25,\ 0.5,\ 0.75,\ 1.0,
\end{equation}
each corresponding to a different physical $\rchi=u\,f_\chi^{\max}(m_\chi,M)$ depending on $M$ and on where $m_\chi$ falls relative to the two regimes of the ceiling in Fig.~\ref{fig:ceiling}; a fixed value of $u$ therefore does not correspond to a fixed $\rchi$ along a sequence or across $m_\chi$.

\begin{figure}[t]
\IfFileExists{fig1_mr_sequences_supported.pdf}{\includegraphics[width=\columnwidth]{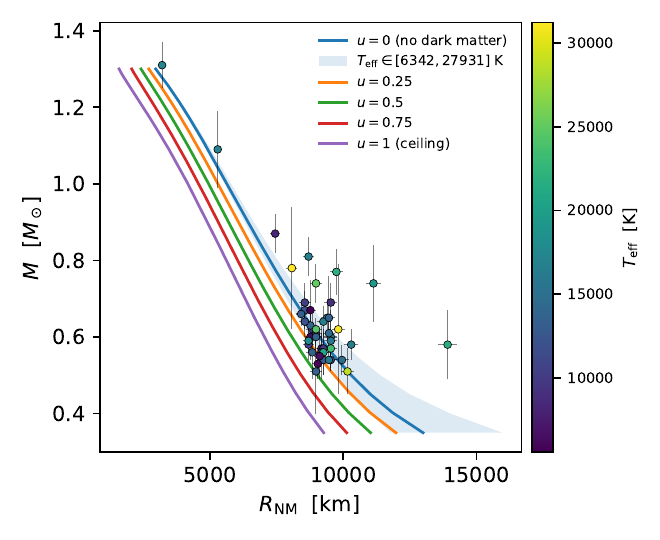}}{\fbox{\parbox{0.92\columnwidth}{\centering Placeholder for Fig.~\ref{fig:mr}: mass-radius sequences.}}}
\caption{Mass-radius relation for standard white dwarfs and fermionic dark-matter-admixed configurations, at $m_\chi=1\,{\rm GeV}$ and the sample's median $T_{\rm eff}$; the shaded band shows how far the $u=0$ baseline alone shifts across the sample's 5th--95th percentile $T_{\rm eff}$ range. Points are the empirical measurements of Ref.~\cite{Raddi2025}, colored by their own $T_{\rm eff}$ so each can be read against the curve appropriate to its temperature. Curves are labeled by $u$ alone because they are \emph{not} fixed-$\rchi$ sequences: since $\rchi=u\,f_\chi^{\max}(M)$ and the ceiling collapses toward $M_{\rm max}$, $\rchi$ varies by more than two orders of magnitude along each curve (for $u=1$: $\rchi=0.15$ at $0.35\,\Msun$ falling to $0.022$ at $1.30\,\Msun$). The $u=1$ curve is the ceiling locus, i.e.\ the boundary of the adopted equilibrium domain, where the central electron Fermi momentum reaches the onset of electron capture on $^{16}$O.}
\label{fig:mr}
\end{figure}

Representative sequences at $m_\chi=1\,{\rm GeV}$ are shown in Fig.~\ref{fig:mr}. Increasing the dark-matter content moves the configurations toward smaller radii at fixed mass throughout, in agreement with Refs.~\cite{Carvalho2025,CarvalhoTidal2026}. The magnitude of the effect is strongly mass dependent: at $u=1$ and $m_\chi=1\,{\rm GeV}$ the radius is reduced to $0.77$ of its dark-matter-free value at $0.6\,\Msun$, and to $0.54$ at $1.29\,\Msun$, because the star lies close to the maximum-mass turning point, where $dM/dR$ is small, and a small dark core drives a large contraction there. In the small-fraction regime that the data actually probe the response is accurately linear, $\Delta R/R\simeq-2.67\,\rchi$ at $0.6\,\Msun$ and $-4.91\,\rchi$ at $1.0\,\Msun$ for $\mchi=1\,{\rm GeV}$ (constant to better than $1\%$ over $\rchi\lesssim0.01$).

\subsection{Posterior constraint on the dark-matter fraction}

For every fixed fermion mass we calculate the posterior on the reparametrized dark fraction,
\begin{equation}
p(u|D,m_\chi),
\end{equation}
and map the result onto $\rchi=u\,f_\chi^{\max}(m_\chi,M_{\rm ref})$ at a reference stellar mass $M_{\rm ref}$. The principal result is summarized by the $95\%$ upper credible limit,
\begin{equation}
\rchi<f_\chi^{95\%}(m_\chi),
\end{equation}
reported together with the structural ceiling $f_\chi^{\max}(m_\chi,M_{\rm ref})$ itself: a limit that saturates the adopted ceiling supplies no additional exclusion beyond the chosen prior domain.

\begin{figure}[t]
\IfFileExists{fig3_upper_limits_marginal.pdf}{\includegraphics[width=\columnwidth]{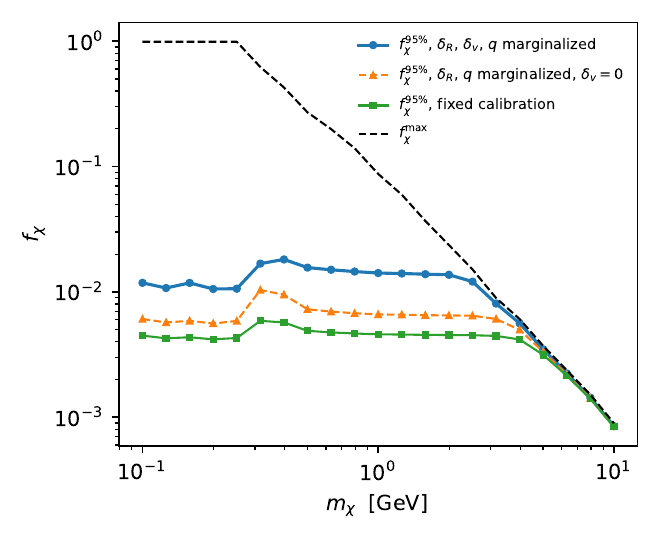}}{\fbox{\parbox{0.92\columnwidth}{\centering Placeholder for Fig.~\ref{fig:limits}: posterior limit vs.\ ceiling.}}}
\caption{Posterior $95\%$ upper credible limit $f_\chi^{95\%}(m_\chi)$, with the radius calibration $\delta_R$, the redshift zero point $\delta_v$ and the thin-envelope fraction $q$ marginalized [Eq.~(\ref{eq:headline})], with $\delta_v=0$ (dashed), and at fixed calibration (Table~\ref{tab:constraints}), together with the structural ceiling $f_\chi^{\max}(m_\chi,M_{\rm ref})$ (the $0.99$ truncation convention on its light-particle branch), at reference mass $M_{\rm ref}=0.6\,\Msun$.}
\label{fig:limits}
\end{figure}

The resulting limits are given in Table~\ref{tab:constraints} and plotted in Fig.~\ref{fig:limits}. We quote the headline over $0.1$--$1\,{\rm GeV}$, where the limit is set by the data rather than by the prior on $u$. Above this range, with the calibration and the zero point marginalized, $u_{95}$ grows from $0.16$ at $1\,{\rm GeV}$ to $0.38$ at $1.6\,{\rm GeV}$, and truncating the prior at $u_{\max}=0.25$ changes the limit by $-1.3\%$, $-13\%$ and $-40\%$ at $1$, $1.26$ and $1.6\,{\rm GeV}$: above about $1\,{\rm GeV}$ the marginal limit depends increasingly on the prior. Marginalizing $\delta_R$, $\delta_v$ and $q$ with the baseline calibration priors, the limit is
\begin{equation}
f_\chi^{95\%}=(10.5\text{--}18.1)\times10^{-3}.
\label{eq:headline}
\end{equation}
The lower and upper ends occur at $\mchi=0.200$ and $0.398\,{\rm GeV}$. The upper end lies where the structural interpolation is least accurate; a direct calculation at this particle mass lowers the limit by $20.9\%$ (Appendix~\ref{sec:systematics:domain}). Away from $0.25$--$0.5\,{\rm GeV}$ this range narrows to $(10.5\text{--}15.6)\times10^{-3}$. At fixed calibration, $\delta_R=0$ with thick envelopes ($q=0$), the range is $(4.2\text{--}5.9)\times10^{-3}$, or $(4.2\text{--}4.9)\times10^{-3}$ away from $0.25$--$0.5\,{\rm GeV}$, and the posterior mean lies between $1.4$ and $2.4\times10^{-3}$. The higher value, $5.9\times10^{-3}$ at $0.32\,{\rm GeV}$, sits on the abrupt change of the ceiling with $M$: at this particle mass $f_\chi^{\max}$ ranges from $0.99$ for the lightest stars of the sample to $0.03$ for the heaviest, so a common $u$ maps to fractions that differ by a factor of about $32$ across the sample, and the value quoted at $M_{\rm ref}$ depends on that mapping. Outside this window the fixed-calibration limit is nearly flat. This flatness reflects a near-degeneracy of the dark-matter response: the fractional radius change depends on $\rchi$ much more strongly than on $\mchi$, so the data constrain essentially the same quantity at every particle mass in this range.

Equation~(\ref{eq:headline}) is a statement about the common-$u$ population model, not a mass-independent limit on every white dwarf. All stars share one value of $u$, so star $i$ carries the fraction $\rchi=u\,f_\chi^{\max}(m_\chi,M_i)$, which falls with mass; the quoted number is this relation evaluated at $M_{\rm ref}=0.6\,\Msun$. At $\mchi=1\,{\rm GeV}$, for example, the same posterior implies $f_\chi^{95\%}=5.6$, $4.6$, $3.3$ and $2.5\times10^{-3}$ at $M=0.5$, $0.6$, $0.8$ and $1.0\,\Msun$, and $1.8\times10^{-3}$ at $1.2\,\Msun$ (fixed calibration). A model in which every star carries the same absolute fraction is a different hypothesis and would give a different limit. Common-physical-fraction and zero-inflated population alternatives (Appendix~\ref{sec:systematics:population}) test different hypotheses and priors, with the zero-inflated test conditional on $m_\chi=1\,{\rm GeV}$ and its stated occupancy prior. Equation~(\ref{eq:headline}) is not a bound on an unrestricted population or on any individual white dwarf.

Above $\simeq3\,{\rm GeV}$ the limit turns over and merges into the ceiling. The ratio $f_\chi^{95\%}/f_\chi^{\max}$ rises from $0.053$ at $1\,{\rm GeV}$ to $0.50$ at $3.2\,{\rm GeV}$ and $0.94$ at $10\,{\rm GeV}$: at the top of the mass range the posterior on $u$ is close to the flat prior, and the $95\%$ quantile simply falls near $0.95$ of the ceiling. The constraint there is dominated by the adopted structural-domain prior. Larger fractions lie outside that prior, rather than being excluded by the observations or shown to be physically impossible. The nominal limit should not be read as an observational one.

\begin{table*}[t]
\caption{Posterior constraints on the dark-matter fraction under the common-$u$ population model at fixed calibration ($\delta_R=\delta_v=0$, $q=0$), at the reference mass $M_{\rm ref}=0.6\,\Msun$. Entries are quoted at computed grid points in $\mchi$. The second and third columns are the posterior mean and the $95\%$ upper limit. The fourth column is the fraction of the structural ceiling that the limit reaches; values approaching unity indicate that the constraint is set by $f_\chi^{\max}$ rather than by the data. The last two columns (marg.) give the $95\%$ upper limit with $\delta_R$, $\delta_v$ and the thin-envelope fraction $q$ marginalized [Eq.~(\ref{eq:headline})], and its ratio to the same structural ceiling. The marginal values at $3.16$ and $10\,{\rm GeV}$ are dominated by the prior and structural ceiling.}
\label{tab:constraints}
\begin{ruledtabular}
\begin{tabular}{cccccc}
$\mchi$ (GeV) & mean & $f_\chi^{95\%}$ & $f_\chi^{95\%}/f_\chi^{\max}$ & $f_\chi^{95\%}$, marg. & $f_\chi^{95\%}/f_\chi^{\max}$, marg.\\
\hline
$0.100$ & $1.5\times10^{-3}$ & $4.5\times10^{-3}$ & $0.0045$ & $1.2\times10^{-2}$ & $0.012$\\
$0.316$ & $2.4\times10^{-3}$ & $5.9\times10^{-3}$ & $0.0094$ & $1.7\times10^{-2}$ & $0.027$\\
$1.00$ & $1.7\times10^{-3}$ & $4.6\times10^{-3}$ & $0.053$ & $1.4\times10^{-2}$ & $0.16$\\
$3.16$ & $1.6\times10^{-3}$ & $4.5\times10^{-3}$ & $0.50$ & $8.1\times10^{-3}$ & $0.90$\\
$10.0$ & $4.1\times10^{-4}$ & $8.4\times10^{-4}$ & $0.94$ & $8.5\times10^{-4}$ & $0.95$\\
\end{tabular}
\end{ruledtabular}
\end{table*}

\subsection{Joint posterior}

The two-dimensional posterior, computed on the $(m_\chi,u)$ grid and mapped to
\begin{equation}
p(m_\chi,\rchi|D)
\end{equation}
via $\rchi=u\,f_\chi^{\max}(m_\chi,M_{\rm ref})$ for display, determines the degeneracy between the fermion mass and dark-matter fraction. The principal figure shows the $68\%$ and $95\%$ credible regions together with the ceiling curve $f_\chi^{\max}(m_\chi,M_{\rm ref})$ of Fig.~\ref{fig:ceiling}, which bounds the adopted equilibrium domain of the plane independently of the data.

\begin{figure}[tb]
\IfFileExists{fig2_joint_posterior_supported.pdf}{\includegraphics[width=\columnwidth]{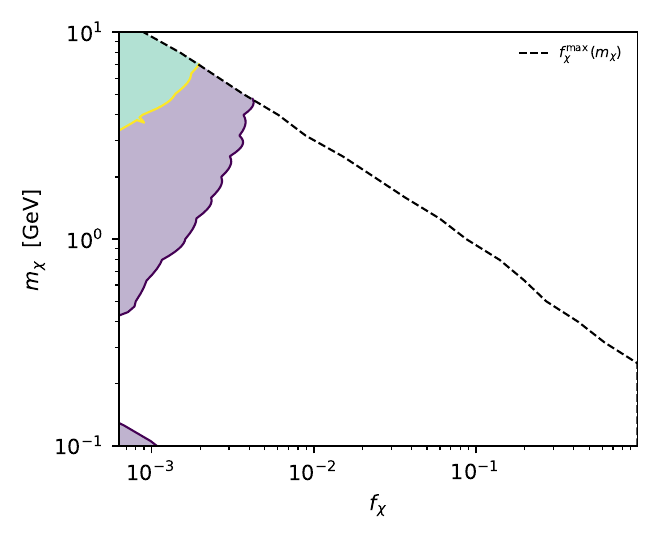}}{\fbox{\parbox{0.92\columnwidth}{\centering Placeholder for Fig.~\ref{fig:posterior}: joint posterior.}}}
\caption{Joint posterior credible regions at fixed calibration in the $(\rchi,m_\chi)$ plane at $M_{\rm ref}=0.6\,\Msun$. The inner (teal, yellow boundary) and outer (purple, dark boundary) shaded regions enclose $68\%$ and $95\%$ highest-posterior-density probability, respectively; their concentration toward high $m_\chi$ reflects the ceiling prior-volume factor discussed in the text. The dashed curve is the structural ceiling $f_\chi^{\max}(m_\chi,M_{\rm ref})$ (with the $0.99$ truncation convention on its light-particle branch), which bounds the prior support.}
\label{fig:posterior}
\end{figure}

At fixed calibration, the marginalized particle-mass posterior is
\begin{equation}
p(m_\chi|D)=\int_0^{1}p(m_\chi,u|D)\,du,
\end{equation}
with $u$ defined in Eq.~(\ref{eq:u-def}); the fixed integration range $[0,1]$ is precisely the point of this reparametrization, since the corresponding range in $\rchi$ itself, $[0,f_\chi^{\max}(m_\chi,M)]$, depends on $m_\chi$.

This marginal is \emph{not} flat: it is smallest, $0.011$ times the prior density, near $\mchi\simeq0.13\,{\rm GeV}$ and rises above that to $5.3$ times it at $10\,{\rm GeV}$. It must not be read as a measurement of the particle mass. The shape is an Occam effect induced by the reparametrization itself, and it tracks the ceiling almost exactly: across the grid $\log p(\mchi|D)$ and $\log f_\chi^{\max}(\mchi)$ are anticorrelated with coefficient $-0.993$, with $p(\mchi|D)\propto(f_\chi^{\max})^{-0.93}$. A prior flat in $u$ spreads the prior over $\rchi\in[0,f_\chi^{\max}(\mchi)]$. For light particles that interval is wide and the data exclude most of it; at $10\,{\rm GeV}$ it is only $8.9\times10^{-4}$ wide and almost none is excluded. The marginal therefore measures the prior volume at each $\mchi$, not the fit, and the mass-radius channel does not identify $\mchi$.

\subsection{Bayesian model comparison}

The standard and DMWD hypotheses are compared via the Savage--Dickey construction of Eq.~(\ref{eq:savage-dickey}), using the marginal posterior density of $u$ at $u=0$ already computed for Fig.~\ref{fig:posterior}. No separate evidence calculation is performed. We obtain
\begin{equation}
\ln B_{10}=-1.88,
\label{eq:bayes-result}
\end{equation}
that is $B_{01}\simeq6.5$ in favor of the standard white-dwarf model over the dark-matter-admixed one, at fixed calibration under the baseline priors. This is weak evidence, set mainly by the prior volume assigned to $u$: the posterior piles up against $\rchi=0$ and the extension is penalized for unused prior volume.

With $\delta_R$, $\delta_v$ and $q$ marginalized, direct integration of both evidences gives $\ln B_{10}=-1.23$, the value that accompanies Eq.~(\ref{eq:headline}). The difference from Eq.~(\ref{eq:bayes-result}) reflects the calibration freedom as well as the prior volume.

Neither value is a detection or an exclusion; the physical output is the credible limit of Eq.~(\ref{eq:headline}). The dependence on the prior density at $u=0$ is shown in Appendix~\ref{sec:systematics:population}.

\begin{figure}[tb]
\IfFileExists{fig7_sigma_prior_posterior.pdf}{\includegraphics[width=\columnwidth]{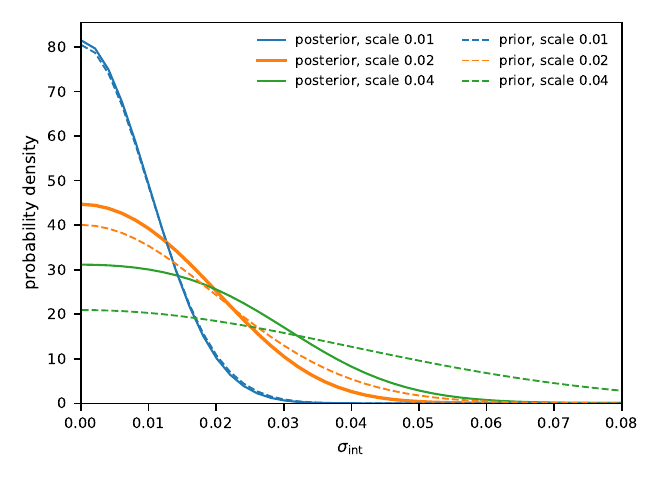}}{\fbox{\parbox{0.92\columnwidth}{\centering Placeholder for Fig.~\ref{fig:sigmaprior}: scatter prior and posterior.}}}
\caption{Marginal posterior of the intrinsic radius scatter $\sigma_{\rm int}$ (solid) and its half-normal prior (dashed) for prior scales $\sigma_0=0.01$, $0.02$ (baseline, thick line) and $0.04$. Both are normalized on the computed interval $10^{-4}\le\sigma_{\rm int}\le0.08$, which truncates the $\sigma_0=0.04$ prior at two scale lengths. The posterior follows the prior scale.}
\label{fig:sigmaprior}
\end{figure}

The marginalized intrinsic scatter is $\sigma_{\rm int}=0.012^{+0.012}_{-0.008}$, i.e.\ about $1.2\%$ in radius, below the adopted $2.5\%$ measurement uncertainty. Its posterior follows the scale of its prior (Fig.~\ref{fig:sigmaprior}), so the data do not determine it. It describes fitted dispersion about Eq.~(\ref{eq:radius-ratio-construction}); it does not bound a coherent reference-radius offset.

\subsection{Residuals and posterior predictive check}
\label{sec:results:residuals}

We test the $u=0$ model star by star with the leave-one-out probability integral transform (LOO-PIT) of the radius given the observed redshift. For star $i$, the predictive distribution of $R_i$ conditional on its measured $v_{{\rm gr},i}$ follows from the bivariate Gaussian likelihood of Eq.~(\ref{eq:individual-likelihood}) at $u=0$: it is a mixture over the latent mass, weighted by the probability of the observed redshift at each mass, and it is averaged over $\sigma_{\rm int}$ with the posterior of the other $N-1$ stars and the redshift of star $i$. We write $z_i=\Phi^{-1}(\mathrm{PIT}_i)$, so that $z_i<0$ means a radius smaller than predicted, the direction of a dark-matter contraction. The statistics below are calibrated against $2000$ posterior predictive replicates of the whole sample, drawn with $\sigma_{\rm int}$ and every latent mass from their posteriors; the replicates include the correlation that the redshift noise induces between $z_i$ and the inferred mass.

\begin{figure*}[t]
\IfFileExists{fig6_primary_residuals.pdf}{\includegraphics[width=\textwidth]{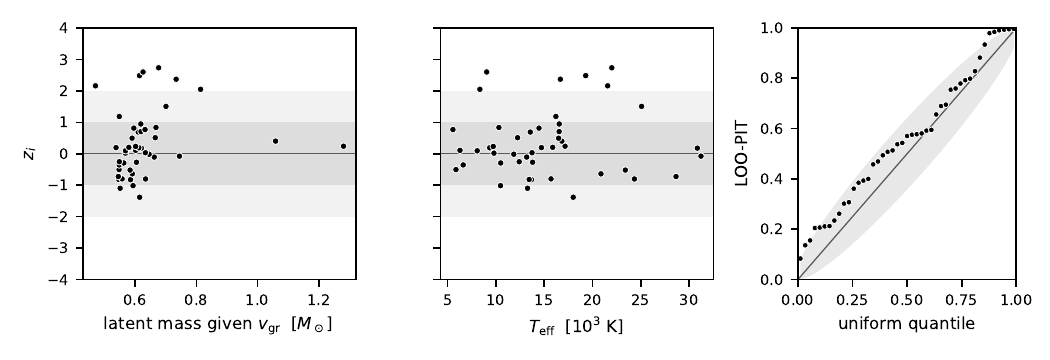}}{\fbox{\parbox{0.92\textwidth}{\centering Placeholder for Fig.~\ref{fig:residuals}: residuals.}}}
\caption{Leave-one-out residuals of the radius given the redshift under the $u=0$ model, for the $N=45$ stars of the primary sample. Left and center: $z_i$ against the latent mass inferred from the redshift and against $T_{\rm eff}$; shaded bands mark $|z|\le1$ and $|z|\le2$. Right: sorted LOO-PIT values against uniform quantiles, with the pointwise $95\%$ band for $N$ independent uniform draws.}
\label{fig:residuals}
\end{figure*}

Figure~\ref{fig:residuals} shows the result. No star is an outlier: the largest $|z_i|$ is $2.7$ (predictive $p=0.23$), and the sum $\sum_iz_i^2=52$ is typical of the replicates ($p=0.18$). The correlation of $z_i$ with the latent mass, $0.42$, is consistent with the value $0.27$ that the model itself produces ($p=0.23$), and there is no correlation with $T_{\rm eff}$ ($0.05$, $p=0.79$). The PIT values are consistent with uniformity ($p=0.33$). The mean residual, however, is positive, $\bar z=0.32$ (two-sided posterior predictive $p=0.016$): the observed radii lie on average slightly above the thick-envelope reference, opposite to the direction of a dark-matter contraction. The calibration parameter $\delta_R$ allows a coherent reference-radius shift. We introduced its headline marginalization after this residual check.

\paragraph{Expected limits under the null.}
At $m_\chi=1\,{\rm GeV}$, we refit $256$ null catalogs after drawing the shared calibration, scatter and envelope fraction, and the individual stellar masses and envelope states, from their joint posterior under $u=0$. The temperatures, measurement errors and selected star identities remain fixed. Refitting with the same priors gives a median $95\%$ upper limit $u_{95}=0.159$, with a central $68\%$ range $0.133$--$0.191$. The observed value, $0.162$, lies at percentile $55.1$ of this conditional distribution. This comparison does not indicate an unusually strong observed limit. It is a null-posterior predictive sensitivity calculation, not a frequentist coverage test, and does not validate the compressed source likelihood. The expected-limit calculation has not been extended across the particle-mass interval of Eq.~(\ref{eq:headline}).

A posterior predictive check of the calibration-marginalized model at $1\,{\rm GeV}$ gives upper-tail probabilities $0.436$ for the summed squared residuals in $(R,\vgr)$ and $0.357$ for the mean redshift residual, so neither discrepancy is extreme.

\section{Discussion}
\label{sec:discussion}

Because our inference treats $\rchi$ as an equilibrium parameter rather than the outcome of steady-state capture, the resulting upper bound constrains dark-matter cores assembled at star formation or through dissipative dark-sector processes without assuming nongravitational interactions with ordinary matter. Direct-detection experiments such as LUX-ZEPLIN set world-leading nucleon-scattering limits down to $5\,{\rm GeV}$ in a dedicated low-mass search~\cite{LZLight2025} and for $\mchi\ge9\,{\rm GeV}$ in its main exposure~\cite{LZMain2025}, but they require a matter coupling and do not probe a purely gravitational component. The white-dwarf structural bound is therefore complementary both to direct detection, particularly across the sub-GeV regime, and to white-dwarf tests of ultralight bosonic dark matter~\cite{Mourelle2026}.

In the small-fraction regime ($\Delta R/R\simeq-2.67\,\rchi$ at $0.6\,\Msun$ and $1\,{\rm GeV}$), a $1\%$ coherent shift in the reference radius or a $1\,{\rm km\,s^{-1}}$ ($\simeq3\%$) shift in the gravitational-redshift zero point mimics a dark fraction of order $(0.4\text{--}1)\times10^{-2}$. Systematic calibration uncertainties, rather than the statistical uncertainty of the $45$-star sample, therefore set the headline sensitivity ($1.4\times10^{-2}$ versus $4.6\times10^{-3}$ at fixed calibration for $\mchi=1\,{\rm GeV}$). Table~\ref{tab:systematicsoverview} summarizes the main modeling assumptions and sensitivity tests, which are detailed in Appendix~\ref{sec:systematics}. On the data side, the main approximation is the compressed $(\vgr,R)$ likelihood: the catalog radii come from a joint atmosphere and redshift fit, whereas our baseline treats them as independent of the redshifts. Bypassing the catalog summaries at $1\,{\rm GeV}$ through a joint fit to Gaia XP spectra, parallaxes, and redshifts raises the upper limit by $15.6\%$ (Appendix~\ref{sec:systematics:calibration}), motivating a full inference directly from spectrophotometry, parallaxes, and line-core redshifts across all particle masses.

\begin{table}[tb]
\caption{Principal modeling assumptions and representative effects on $f_\chi^{95\%}$ (detailed in Appendix~\ref{sec:systematics}). Fixed-calibration shifts are quoted at $\mchi=1\,{\rm GeV}$ relative to $4.6\times10^{-3}$ unless noted otherwise.}
\label{tab:systematicsoverview}
\begin{ruledtabular}
\begin{tabular}{lp{0.60\columnwidth}}
Ingredient & Treatment and sensitivity\tabularnewline
\hline
Shared calibration & \raggedright Gaussian priors of $1\%$ in $\delta_R$ and $1\,{\rm km\,s^{-1}}$ in $\delta_v$ dominate the marginal limit; fixed $\pm1\%$ radius or $\mp1\,{\rm km\,s^{-1}}$ redshift shifts move the limit by $-22\%/+33\%$ or $+103\%/-40\%$.\tabularnewline
Scatter and envelopes & \raggedright Marginalizing $\sigma_{\rm int}$ changes limits by $\le8\%$ over a $16\times$ range in prior scale; thin-envelope fraction $q\sim\mathcal U(0,1)$ is marginalized, and cooling-track families agree within $-12\%$ to $+6\%$.\tabularnewline
Population model & \raggedright Baseline shares $u=\rchi/f_\chi^{\max}$ across stars; at $1\,{\rm GeV}$, common-$\rchi$ gives $\rchi<8.65\times10^{-3}$, whereas a zero-inflated population weakens the occupied-star bound ($u<0.649$).\tabularnewline
Source likelihood & \raggedright Compressed $(\vgr,R)$ fit neglects source-fit coupling; a joint Gaia XP, parallax, and redshift fit at $1\,{\rm GeV}$ raises $f_\chi^{95\%}$ by $+15.6\%$.\tabularnewline
Thermal ratio model & \raggedright Cold two-fluid radius ratios are applied to warm reference tracks; an isentropic warm-ion two-fluid check shifts $u_{95}$ by $-5\%$ at $1\,{\rm GeV}$.\tabularnewline
Equilibrium domain & \raggedright Bounded by $^{16}$O electron capture ($x_{e,c}^{\max}=21.85$) or $\rchi=0.99$; raising the cap to $22.8$ changes limits by $\le2.4\%$ away from $0.32\,{\rm GeV}$, and a direct solve at $0.398\,{\rm GeV}$ lowers the peak interpolated limit by $20.9\%$.\tabularnewline
Independent masses & \raggedright Six dynamical/lensing and two eclipsing white dwarfs avoid the redshift zero point and yield consistent bounds $2.4$--$2.6\times$ and $5.9$--$8.5\times$ weaker below $1\,{\rm GeV}$.\tabularnewline
Prior volume & \raggedright Above $\simeq1\,{\rm GeV}$ prior sensitivity grows, and above $\simeq3\,{\rm GeV}$ limits saturate $f_\chi^{\max}$; the $\mchi$ marginal reflects prior volume rather than a mass measurement.\tabularnewline
\end{tabular}
\end{ruledtabular}
\end{table}

On the modeling side, our forward model does not infer finite-temperature interior profiles, hydrogen-envelope masses, core carbon-to-oxygen ratios, rotation, or weak magnetic fields for individual stars; the intrinsic scatter $\sigma_{\rm int}$ and the shared parameters $(\delta_R,\delta_v,q)$ capture only population-level averages and dispersion. Likewise, assuming a single ceiling-relative fraction $u$ across the sample tests a uniform population scenario rather than star-to-star variation. As the zero-inflated test at $1\,{\rm GeV}$ illustrates (Table~\ref{tab:marginalpopulation}), a subpopulation of dark-matter-rich white dwarfs is constrained much more weakly and depends on the assumed occupancy prior, making a hierarchical population distribution a natural next step.

Finally, for all dark fractions allowed by the data, the dark core remains confined inside the ordinary-matter photosphere ($R_\chi<R_{\rm NM}$), with an exterior dark halo appearing only for $\mchi\le0.32\,{\rm GeV}$ and $\rchi\gtrsim0.25$ (where an exterior-shell redshift correction leaves the primary limits unchanged). Whenever $R_\chi<R_{\rm NM}$, the exterior spacetime is vacuum Schwarzschild with total mass $M$, so every surface or orbital observable (photometric radius, gravitational redshift, surface gravity, and dynamical, eclipse, or lensing mass) depends on the dark component solely through $(M,R_{\rm NM})$. Better mass-radius data and atmosphere calibrations can tighten the upper bound on $\rchi$, but they cannot break the degeneracy between $\mchi$ and $\rchi$. Breaking that degeneracy requires observables sensitive to the interior mass distribution $m(r)$, such as $g$-mode period spacings in pulsating white dwarfs, cooling rates and the core-crystallization pile-up in the Gaia Hertzsprung--Russell diagram~\cite{Tremblay2019}, or the tidal deformability of inspiraling double white dwarfs~\cite{CarvalhoTidal2026,Ryan2022}.

\section{Conclusions}
\label{sec:conclusions}

We asked whether present white-dwarf data can test the presence of fermionic dark matter that couples to ordinary matter only through gravity. We combined general-relativistic two-fluid equilibria, a dark fraction measured relative to its structural ceiling, and the radii and gravitational redshifts of $45$ white dwarfs from Raddi et al.~\cite{Raddi2025}.

The data show no evidence for dark matter. The Bayes factor weakly favors the standard model, $\ln B_{10}=-1.23$ ($-1.88$ at fixed calibration), mainly through the prior volume of the dark fraction. At $1\,{\rm GeV}$ the observed limit lies at percentile $55.1$ of the limits from dark-matter-free catalogs, as expected without a dark component. If all stars carry the same fraction of their ceiling, the $95\%$ upper limit at $0.6\,\Msun$ is $f_\chi^{95\%}=(10.5\text{--}18.1)\times10^{-3}$ for $\mchi=0.1$--$1\,{\rm GeV}$, after marginalizing the radius calibration, the redshift zero point and the envelope thickness. Dark fractions above this limit are disfavored, and the limit is lower in heavier stars. At fixed calibration the limit is $(4.2\text{--}5.9)\times10^{-3}$ (Table~\ref{tab:constraints}). Fractions expected from capture [Eq.~(\ref{eq:capture-estimate})] lie far below this sensitivity. A minority of stars with larger fractions is only weakly constrained (Table~\ref{tab:marginalpopulation}). The data do not measure the particle mass; above about $1\,{\rm GeV}$ the limit depends increasingly on the prior, and above about $3\,{\rm GeV}$ it reaches the structural ceiling.

The limit is conditional on the calibration priors. At $1\,{\rm GeV}$ and fixed calibration, radius offsets of $-1\%$ and $+1\%$ change it by $-22\%$ and $+33\%$; a joint fit to the source spectra, parallaxes and redshifts raises it by $15.6\%$. Dynamical, lensing and eclipsing white dwarfs give consistent, weaker limits. The next steps are interior observables (asteroseismology, cooling and crystallization, tidal deformability), a hierarchical population model and a likelihood built on the primitive photometric and spectroscopic data.

\begin{acknowledgments}
RVL was supported by INCT-FNA (Instituto Nacional de Ci\^encia e Tecnologia, F\'{\i}sica Nuclear e Aplica\c c\~oes), research Project No.~464898/2014-5, and acknowledges support from CAPES/FAPERJ/CNPq. RVL thanks Prof.~Raniere de Menezes (CBPF) for pointing out the lensing mass measurements of Refs.~\cite{Sahu2017,McGill2023}, and Prof.~Geanderson Carvalho (UTFPR) for useful discussions.
\end{acknowledgments}

\section*{Data Availability}
The white-dwarf measurements used in the primary analysis are publicly available in the CDS/VizieR catalog J/A+A/695/A131 \cite{RaddiCatalog2025}. The derived numerical grids and analysis code are available from the corresponding author upon reasonable request at \href{mailto:lobato@cbpf.br}{lobato@cbpf.br}.

\appendix
\section{Detailed sensitivity calculations}
\label{sec:systematics}

Unless stated otherwise, tests in this appendix vary one ingredient about the fixed-calibration baseline ($\delta_R=\delta_v=0$, $q=0$; $f_\chi^{95\%}=4.6\times10^{-3}$ at $1\,{\rm GeV}$, Table~\ref{tab:constraints}), with percentage changes quoted relative to that baseline.

\subsection{Calibration, scatter, and observational likelihood}
\label{sec:systematics:calibration}

\begin{figure}[tb]
\IfFileExists{fig4_systematics_supported.pdf}{\includegraphics[width=\columnwidth]{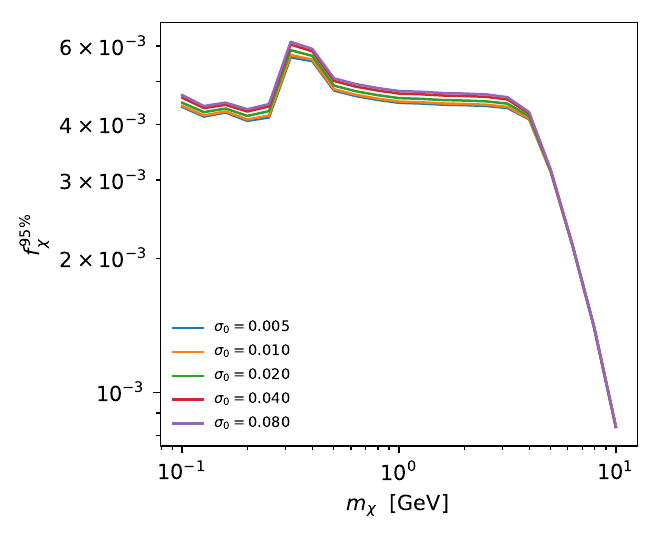}}{\fbox{\parbox{0.92\columnwidth}{\centering Placeholder for Fig.~\ref{fig:systematics}: systematic-uncertainty study.}}}
\caption{Dependence of $f_\chi^{95\%}(\mchi)$ on the assumed scale $\sigma_0$ of the half-normal prior on the intrinsic radius scatter, over a factor of sixteen in $\sigma_0$. The limits differ by at most $8\%$ and converge (to better than $2\%$) from $\mchi\simeq5\,{\rm GeV}$, where the limit is set by the structural ceiling rather than by the data and is therefore independent of the scatter model.}
\label{fig:systematics}
\end{figure}

The intrinsic scatter $\sigma_{\rm int}$ of Eq.~(\ref{eq:radius-likelihood}) represents zero-mean star-to-star departures from the reference relation. Varying the scale $\sigma_0$ of its half-normal prior over $0.005$--$0.08$, a factor of sixteen, moves $f_\chi^{95\%}$ at $1\,{\rm GeV}$ only from $4.47$ to $4.75\times10^{-3}$ and changes $\ln B_{10}$ by $0.02$ (Fig.~\ref{fig:systematics}). The scatter is not determined by the data: its posterior median, $0.007$, $0.012$ and $0.017$ for $\sigma_0=0.01$, $0.02$ and $0.04$, follows the prior (Fig.~\ref{fig:sigmaprior}). The limit is stable because it depends weakly on $\sigma_{\rm int}$, not because the scatter is measured. Applying the scatter to the photometric radius only, instead of to one latent radius shared by both observables, changes the $1\,{\rm GeV}$ limit to $4.80\times10^{-3}$. Propagating the catalog temperature uncertainties through the reference radius changes the limits by at most $0.22\%$.

\begin{figure}[tb]
\IfFileExists{fig5_primary_radius_offsets.pdf}{\includegraphics[width=\columnwidth]{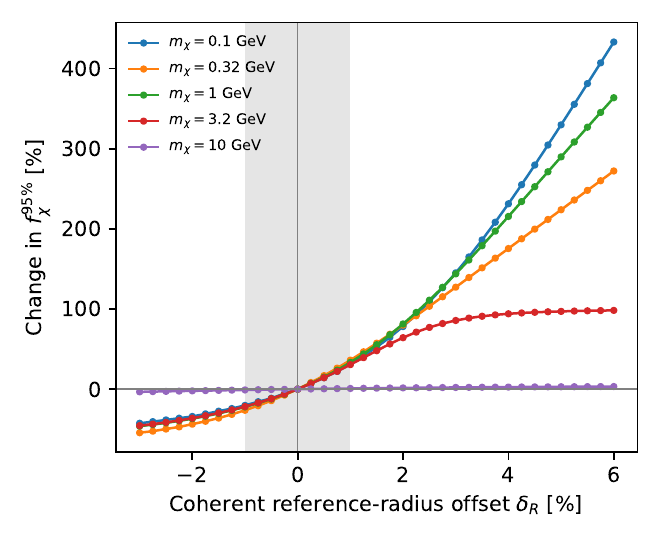}}{\fbox{\parbox{0.92\columnwidth}{\centering Placeholder for Fig.~\ref{fig:primaryoffsets}: coherent radius offsets.}}}
\caption{Change of the primary-sample limit $f_\chi^{95\%}$ at fixed coherent offset $\delta_R$ of all reference radii, relative to $\delta_R=0$, for the same $45$ stars, latent-mass interval and scatter prior. The shaded band marks $|\delta_R|\le1\%$, the width of the fiducial Gaussian prior on $\delta_R$ used for Eq.~(\ref{eq:headline}).}
\label{fig:primaryoffsets}
\end{figure}

The coherent calibration matters much more than the scatter. At fixed offset $\delta_R$ of all reference radii, the $1\,{\rm GeV}$ limit changes from $4.6\times10^{-3}$ at $\delta_R=0$ to $3.56$ and $6.11\times10^{-3}$ for $\delta_R=-1\%$ and $+1\%$, and by $-37\%$ and $+81\%$ for $\pm2\%$ (Fig.~\ref{fig:primaryoffsets}). A positive offset loosens the limit, because larger reference radii leave room for a dark-matter contraction. The $1\%$ width of the $\delta_R$ prior is comparable to the differences between cooling families: at the catalog mass and temperature of the sample stars each covers, the median radii of the modern and older LPCODE \cite{LPCODETables2022,Camisassa2016,Renedo2010} and BaSTI \cite{Salaris2010} sequences differ from thick-envelope Montr\'eal by $-1.4\%$ to $+0.4\%$, and thin-envelope Montr\'eal by $-4.3\%$. Replacing Montr\'eal by these families on their common subsets changes the $1\,{\rm GeV}$ limit by $-12\%$ to $+6\%$, and an all-thin reference changes it by $-52\%$.

Raddi et al.\ obtain $\vgr=v_{\rm WD}-v_{\rm sys}$, with $v_{\rm sys}$ the Gaia DR3 radial velocity of the non-degenerate companion, corrected for the known Gaia offset and for the companion's gravitational redshift ($0.2$--$0.6\,{\rm km\,s^{-1}}$); they estimate line-core pressure shifts below $1\,{\rm km\,s^{-1}}$ and mean differences of $0.8$--$1.5\,{\rm km\,s^{-1}}$ between H$\alpha$+H$\beta$ and H$\alpha$-only velocities \cite{Raddi2025}. The baseline uses the H$\alpha$+H$\beta$ redshifts; the H$\alpha$-only redshifts are higher by $+1.1\,{\rm km\,s^{-1}}$ on average and change the fixed-calibration $1\,{\rm GeV}$ limit by $-44\%$. A common shift of all redshifts by $-1$, $-0.5$, $+0.5$ and $+1\,{\rm km\,s^{-1}}$, about $3\%$ of the median redshift of $30\,{\rm km\,s^{-1}}$, changes it by $+103\%$, $+41\%$, $-25\%$ and $-40\%$: the zero point matters as much as the radius calibration, which is why the headline marginalizes both.

Under the dark-matter model the posterior gives $\delta_R=+0.6\pm0.9\%$, $\delta_v=-1.3\pm0.6\,{\rm km\,s^{-1}}$ and $q=0.37\pm0.25$, with correlation $+0.33$ between $\delta_R$ and $\delta_v$. Without dark matter the evidence peaks at $\delta_R=+2.0\%$ ($\Delta\ln Z=1.6$ relative to $\delta_R=0$) when $\delta_v=0$, and at $\delta_v=-2.0\,{\rm km\,s^{-1}}$ ($\Delta\ln Z=3.9$ relative to $\delta_v=0$) when $\delta_R=0$. Both preferences and the positive mean residual (Sec.~\ref{sec:results:residuals}) are consistent with one mean offset of the stars from the thick-envelope relation; the data do not separate a radius offset from a redshift offset. The zero-centered $1\,{\rm km\,s^{-1}}$ prior on $\delta_v$ is an assumption, not an external calibration: Gaia DR3 velocities include no convective correction \cite{KatzRVS2022}, and an uncorrected convective blueshift of the companions would favor a negative zero point. At $1\,{\rm GeV}$, against $14.1\times10^{-3}$ for the headline priors, fixing $\delta_v=0$ gives $6.6\times10^{-3}$, $\delta_R$ prior widths of $0.5\%$ and $2\%$ give $13.0$ and $17.8\times10^{-3}$, and a $\delta_v$ prior width of $2\,{\rm km\,s^{-1}}$ gives $20.5\times10^{-3}$. Table~\ref{tab:calibrationextent} extends this test at $1\,{\rm GeV}$ to broad priors on symmetric domains, $\delta_R\in[-0.8,0.8]$ and $\delta_v\in[-80,80]\,{\rm km\,s^{-1}}$. Broad radius priors weaken the bound substantially and can change the sign of $\ln B_{10}$; the limit depends on the assumed calibration accuracy. Allowing the calibration to vary linearly with stellar mass, $1+\delta_R+a(M/\Msun-0.6)$ with $a\sim\mathcal U(-0.02,0.02)$, changes $u_{95}$ by $-0.5\%$, and letting the thin-envelope fraction vary with $T_{\rm eff}$ as a power law with an exponent uniform in $[-1,1]$ changes $u_{95}$ at $1\,{\rm GeV}$ by $-0.1\%$.

\begin{table}[tb]
\caption{Calibration-prior sensitivity at $m_\chi=1\,{\rm GeV}$. Each row uses zero-mean Gaussian priors with the stated widths, truncated to the symmetric domains given in the text and normalized under both hypotheses. The uniform common-$u$ prior is retained. These are conditional sensitivity calculations; the broad widths are not external calibration measurements.}
\label{tab:calibrationextent}
\begin{ruledtabular}
\begin{tabular}{cccc}
$\sigma_{\delta_R}$ (\%) & $\sigma_{\delta_v}$ (${\rm km\,s^{-1}}$) & $u_{95}$ & $\ln B_{10}$ \\
\hline
$1$ & $1$ & $0.162$ & $-2.52$ \\
$2$ & $1$ & $0.207$ & $-2.24$ \\
$10$ & $1$ & $0.684$ & $-0.25$ \\
$20$ & $1$ & $0.871$ & $0.51$ \\
$1$ & $10$ & $0.298$ & $-1.28$ \\
$1$ & $20$ & $0.301$ & $-1.26$ \\
$20$ & $20$ & $0.903$ & $0.93$ \\
\end{tabular}
\end{ruledtabular}
\end{table}

The catalog summaries also imply an approximate radius--redshift correlation for each star. Since $\ln M=\ln\vgr+\ln R$ in the model, linear propagation gives $r_{Rv}=(\rho\,s_M-s_R)/s_v$, with fractional errors $s_x=\sigma_x/x$ and $s_R=0.025$. Across the $45$ stars $r_{Rv}$ ranges from $-0.72$ to $0.92$, and using these per-star correlations changes the fixed-calibration $1\,{\rm GeV}$ limit by $+12\%$. Because the source fit also constrains the mass through the model fluxes, these are approximate posterior correlations rather than measured covariances; moreover, the catalog $\sigma_M$ and $\rho(M,R)$ do not determine a unique per-star $\sigma_R$, since first-order propagation of $v=GM/(Rc)$ has no positive solution for $24$ of the $45$ stars and two for $8$.

To test the compressed likelihood without these catalog summaries, we fit the $45$ stars at $m_\chi=1\,{\rm GeV}$ directly to their Gaia XP fluxes, parallaxes and measured redshifts. We form 22 bands of width $30\,{\rm nm}$ over $350$--$1010\,{\rm nm}$ from the externally calibrated Gaia DR3 BP/RP spectra~\cite{GaiaXPExternal2023}, propagate the published coefficient covariances, and model them with the Koester pure-hydrogen atmospheres~\cite{KoesterAtmospheres2010} and Fitzpatrick extinction with $R_V=3.1$~\cite{Fitzpatrick1999}, scaled by $(R/d)^2$. Each star's mass, temperature, radius, distance and extinction are inferred together with $u$, the scatter, $\delta_R$, $\delta_v$ and $q$, using the same structural response, reference radii and priors as the headline. The joint fit gives $u_{95}=0.18713$, or $f_\chi^{95\%}=16.33\times10^{-3}$ at $0.6\,\Msun$, against $u_{95}=0.16193$ from the compressed likelihood with the same priors, a limit $15.6\%$ higher. The two calculations also differ in the atmosphere likelihood and latent variables, so this is a comparison of likelihood models rather than an isolated correction; XP calibration and atmosphere-model uncertainties are not included.

\subsection{Sample selection and independent mass methods}
\label{sec:systematics:samples}

Table~\ref{tab:masscuts} repeats the fixed-calibration inference for other mass cuts, for WD\,1147+255 reinstated, for other radius uncertainties $\sigma_R$, and with the spectroscopic $\log g$ added. All cuts act on the catalog mass $M^{\rm obs}\propto\vgr^{\rm obs}R^{\rm obs}$; because $\vgr R=GM/c$ is unchanged by a dark component or by the shared scatter, which move $R$ and $\vgr$ in opposite directions, the selection carries no information on $u$ to first order.

\begin{table*}[t]
\caption{Sensitivity of the constraint to mass cuts, the WD\,1147+255 exclusion, the adopted radius uncertainty $\sigma_R$, and the addition of a spectroscopic $\log g$ factor. The $M\ge0.6\,\Msun$ and $\sigma_R$ variants agree with the baseline to within $12\%$ in $f_\chi^{95\%}(1\,{\rm GeV})$ and $0.20$ in $\ln B_{10}$. The no-cut row adds a star that lies outside the carbon-oxygen reference model (see text). The $\log g$ rows add an observable under an extra independence approximation. They use catalog errors alone or the empirical error floor defined below.}
\label{tab:masscuts}
\begin{ruledtabular}
\begin{tabular}{lccccc}
Variant & $N$ & $f_\chi^{95\%}(0.1\,{\rm GeV})$ & $f_\chi^{95\%}(1\,{\rm GeV})$ & $f_\chi^{95\%}(10\,{\rm GeV})$ & $\ln B_{10}$\\
\hline
Baseline ($M\ge0.5\,\Msun$, $\sigma_R=2.5\%$) & 45 & $4.47\times10^{-3}$ & $4.58\times10^{-3}$ & $0.84\times10^{-3}$ & $-1.88$\\
$M\ge0.6\,\Msun$ & 26 & $4.05\times10^{-3}$ & $4.05\times10^{-3}$ & $0.83\times10^{-3}$ & $-2.08$\\
No mass cut & 48 & $4.15\times10^{-3}$ & $3.78\times10^{-3}$ & $0.83\times10^{-3}$ & $-2.09$\\
Incl.\ WD\,1147+255 & 46 & $3.01\times10^{-3}$ & $3.62\times10^{-3}$ & $0.83\times10^{-3}$ & $-2.13$\\
$\sigma_R=2.0\%$ & 45 & $4.05\times10^{-3}$ & $4.16\times10^{-3}$ & $0.84\times10^{-3}$ & $-1.95$\\
$\sigma_R=3.0\%$ & 45 & $5.01\times10^{-3}$ & $5.10\times10^{-3}$ & $0.84\times10^{-3}$ & $-1.81$\\
$+$ spectroscopic $\log g$ & 45 & $6.35\times10^{-3}$ & $6.43\times10^{-3}$ & $0.85\times10^{-3}$ & $-1.51$\\
$+$ spectroscopic $\log g$, empirical floor & 45 & $4.3\times10^{-3}$ & $4.3\times10^{-3}$ & $0.84\times10^{-3}$ & $-1.93$\\
\end{tabular}
\end{ruledtabular}
\end{table*}

The cut $M\ge0.6\,\Msun$ removes $19$ stars and changes the $1\,{\rm GeV}$ limit by $-12\%$, so the low-mass end, where the carbon-oxygen model is least secure, does not drive the limit; $\sigma_R=2.0\%$ and $3.0\%$ give $-9\%$ and $+11\%$. Removing the mass cut changes the limit by $-18\%$, mainly through 1011+0536 ($M=0.41\pm0.07\,\Msun$), whose radius exceeds the carbon-oxygen reference at every mass in the supported interval; stars outside the reference model must be excluded rather than absorbed into the scatter. Reinstating WD\,1147+255, whose mass Raddi et al.\ flag as unreliable, changes the limit by $-21\%$, or by $+62\%$ with photometric-only scatter. Leaving out one baseline star at a time changes it by $-6\%$ to $+14\%$, and including the magnetic white dwarf 1426$-$5716 by $+23\%$; no single star controls the limit.

The spectroscopic $\log g_{\rm model}=\log_{10}[GM/(R^{\rm true})^2]$ depends on the same latent radius as $R$ and $\vgr$ and enters the same joint Gaussian, under the approximation that it is independent of the catalog radius. With the Tremblay 3D gravities the $1\,{\rm GeV}$ limit changes by $+40\%$, and with the Koester 1D gravities by $-10\%$; the two reductions differ by $0.08\,{\rm dex}$ on average, far more than the quoted errors, as expected for 1D and 3D reductions of convective DA atmospheres \cite{Tremblay2013}. Adding an empirical error floor of $0.077\,{\rm dex}$, set by the scatter of the gravity residuals, reduces the Tremblay change to $-6.1\%$. We therefore do not use $\log g$ in the headline.

Because the Raddi et al.\ masses follow from $\vgr$ and the photometric radius, a dark-matter signal and a redshift systematic enter the same quantity. We therefore also use six carbon-oxygen white dwarfs whose masses come from dynamics or lensing: Sirius\,B ($1.018\pm0.011\,\Msun$) \cite{Bond2017Sirius}, 40\,Eri\,B ($0.573\pm0.018\,\Msun$) \cite{Bond2017EriB} and Procyon\,B ($0.592\pm0.006\,\Msun$) \cite{Bond2015Procyon} from visual-binary orbits, Stein\,2051\,B ($0.675\pm0.051\,\Msun$) from gravitational lensing \cite{Sahu2017}, and the eclipsing systems CSS\,21357 and SDSS\,J1307+2156 \cite{Parsons2017}. None is in the Raddi et al.\ sample. LAWD\,37 also has a lensing mass, $0.56\pm0.08\,\Msun$ \cite{McGill2023}, but its photometric radius was fitted with a carbon-oxygen mass-radius relation, so we do not use it. The sample shares the Bédard et al.\ reference radii and the ratio construction, and four of its radii rely on atmosphere fluxes, so it tests a different mass method rather than a different structural model. The forward model uses the ratio construction of Eq.~(\ref{eq:radius-ratio-construction}), with an equal thick/thin envelope mixture for the hydrogen-atmosphere stars and thin envelopes for the helium-atmosphere Procyon\,B and Stein\,2051\,B \cite{Bond2017EriB}, Gaussian mass-radius correlations, and a separate intrinsic scatter. For Sirius\,B we optionally add its measured gravitational redshift, $\vgr=80.65\pm0.77\,{\rm km\,s^{-1}}$ \cite{Joyce2018}.

\begin{table}[tb]
\caption{$95\%$ upper limits on $\rchi$ at $M_{\rm ref}=0.6\,\Msun$ from the Raddi et al.\ sample (the fixed-calibration baseline of Table~\ref{tab:constraints}), from the six-star dynamical-mass sample alone (without and with the Sirius\,B redshift), and from their combination. Entries are in units of $10^{-3}$. All columns share the baseline population and scatter priors and the structural interpolant of the baseline.}
\label{tab:dynamical}
\begin{ruledtabular}
\begin{tabular}{cccccc}
$\mchi$ (GeV) & Raddi & Dyn. & Dyn.$+\vgr$ & Joint & Joint$+\vgr$\\
\hline
$0.100$ & $4.5$ & $10.6$ & $9.1$ & $3.8$ & $3.5$\\
$0.316$ & $5.9$ & $14.7$ & $14.2$ & $5.6$ & $5.5$\\
$1.00$ & $4.6$ & $11.7$ & $10.6$ & $4.1$ & $4.0$\\
$3.16$ & $4.5$ & $8.0$ & $7.7$ & $4.0$ & $3.9$\\
$10.0$ & $0.84$ & $0.85$ & $0.85$ & $0.84$ & $0.84$\\
\hline
$\ln B_{10}$ & $-1.88$ & $-1.16$ & $-1.24$ & $-1.91$ & $-1.94$\\
\end{tabular}
\end{ruledtabular}
\end{table}

On its own the dynamical-mass sample is consistent with no dark matter and gives $11.7\times10^{-3}$ at $1\,{\rm GeV}$ and fixed calibration, a factor $2.4$--$2.6$ weaker than the primary sample at the tabulated masses up to $1\,{\rm GeV}$ (Table~\ref{tab:dynamical}). Apart from the optional Sirius\,B redshift, its masses do not depend on the redshift zero point. At fixed calibration, combining the samples tightens the limit by $5$--$16\%$ up to $3.16\,{\rm GeV}$. At $1\,{\rm GeV}$, combining them while marginalizing the shared $\delta_R$, $\delta_v$ and $q$ with the headline priors gives $11.76\times10^{-3}$, $-16.7\%$ relative to the primary sample alone ($14.13\times10^{-3}$). We keep the primary sample as the headline because four of the six dynamical radii come from atmosphere fits whose model systematics and radius--temperature covariances are not published.

The two eclipsing stars give radii from eclipse geometry, without an atmosphere-flux normalization. They are the only components of the compilation of Ref.~\cite{Parsons2017} with $M\ge0.55\,\Msun$ inside the reference temperature domain whose geometry does not use the gravitational redshift. Alone they give $28.9\times10^{-3}$ at $1\,{\rm GeV}$, $5.9$--$8.5$ times weaker than the fixed-calibration primary limit below $1\,{\rm GeV}$, and $\ln B_{10}=-0.82$ (Table~\ref{tab:eclipse}). Two stars with geometric radii do not contradict the primary result; they do not test it at its precision.

\begin{table}[tb]
\caption{$95\%$ upper limits on $\rchi$ at $M_{\rm ref}=0.6\,\Msun$ from the eclipsing pair alone, compared with the Raddi et al.\ sample at fixed calibration (Table~\ref{tab:constraints}), in units of $10^{-3}$. Both use the structural interpolant of the baseline. The last column is the ratio of the two limits. Above $\simeq3\,{\rm GeV}$ the pair's limit approaches the structural ceiling ($u^{95\%}\simeq0.95$).}
\label{tab:eclipse}
\begin{ruledtabular}
\begin{tabular}{cccc}
$\mchi$ (GeV) & Eclipsing pair & Raddi & Ratio\\
\hline
$0.100$ & $37.8$ & $4.47$ & $8.5$\\
$0.316$ & $34.5$ & $5.87$ & $5.9$\\
$1.00$ & $28.9$ & $4.58$ & $6.3$\\
$3.16$ & $8.45$ & $4.45$ & $1.9$\\
$10.0$ & $0.850$ & $0.838$ & $1.0$\\
\end{tabular}
\end{ruledtabular}
\end{table}

\subsection{Stellar-model domain and interpolation}
\label{sec:systematics:domain}

Above about $0.3\,{\rm GeV}$ the ceiling is set by the cap $x_{e,c}^{\rm max}=21.85$ at the onset of electron capture on $^{16}$O, a modeling choice for the core composition. Raising the cap to $x_{e,c}^{\rm max}=22.8$ changes the fixed-calibration limit by at most $2.4\%$ below $1.6\,{\rm GeV}$, except $+20\%$ at $0.32\,{\rm GeV}$, where the ceiling changes abruptly with $M$. Raising it to $x_{e,c}^{\rm max}=50$ ($2.4\times10^{11}\,{\rm g\,cm^{-3}}$, just below neutron drip \cite{Carvalho2025}) increases the ceiling by a factor $1.8$ for $\mchi\ge1\,{\rm GeV}$; the limit changes by at most $2\%$ below $0.18\,{\rm GeV}$ and between $0.75$ and $1.6\,{\rm GeV}$, by $-41\%$ to $+21\%$ between $0.2$ and $0.7\,{\rm GeV}$, and by $+77\%$ at $10\,{\rm GeV}$, where it follows the ceiling. The data-driven limit is thus insensitive to the cap below $0.2\,{\rm GeV}$ and between $0.75$ and $1.6\,{\rm GeV}$, but not between $0.2$ and $0.7\,{\rm GeV}$ or above $3\,{\rm GeV}$.

The structural interpolation is least accurate near the rapid change of the ceiling with $M$. At $\mchi=0.398\,{\rm GeV}$, the upper end of the headline range, we solved the structure at this particle mass directly and used it in the likelihood of all $45$ stars with the headline priors. Compared with an interpolated calculation under the same priors, the limit falls from $16.73$ to $13.24\times10^{-3}$, by $20.9\%$; $5.7\%$ comes from the likelihood and the rest from the ceiling at $0.6\,\Msun$, $0.35699$ instead of $0.42524$. The interpolated value lies below the baseline $18.1\times10^{-3}$ because its ceiling at this mass is slightly lower. The upper end of the headline range therefore depends on the structural interpolation and is likely an overestimate; outside $0.25$--$0.5\,{\rm GeV}$ the range is $(10.5\text{--}15.6)\times10^{-3}$.

For Sirius\,B, 40\,Eri\,B and the two eclipsing stars we also tested the ratio construction of Eq.~(\ref{eq:radius-ratio-construction}) with a finite-temperature two-fluid model, adding an isentropic ion pressure calibrated to reproduce each star's thick-envelope reference radius. For $10^{-3}\le\rchi\le0.02$ the warm and cold radius ratios differ by at most $0.3\%$ of the radius, and the warm response is typically $2\%$ weaker than the cold one; the limit on $u$ from these four stars changes by $-5\%$ at $1\,{\rm GeV}$. The test models only ion entropy, not the envelope.

Extending the latent-mass integral from the supported $[0.35,1.30]\,\Msun$ to $[0.20,1.40]\,\Msun$, with extrapolated interpolants, changes the limits by at most $1.5\%$; no baseline star is best fitted at an edge of the supported interval, and omitting the stars nearest the edges, 1140$-$3142 and 0608$-$0059, changes the $1\,{\rm GeV}$ limit by $+4.4\%$ and $+0.4\%$.

\subsection{Population and prior sensitivity}
\label{sec:systematics:population}

At $m_\chi=1\,{\rm GeV}$, with the headline calibration, scatter and envelope priors, we compare the common-$u$ baseline with two other populations (Table~\ref{tab:marginalpopulation}). In the common-$\rchi$ model all stars carry the same physical fraction $\rchi$, with a uniform prior up to the smallest ceiling over the latent-mass interval, $F=21.73\times10^{-3}$. In the zero-inflated model each star carries dark matter with probability $\eta\sim\mathcal U(0,1)$, shared by the sample, and occupied stars share $u\sim\mathcal U(0,1)$. All three are consistent with no dark component. The zero-inflated amplitude limit is much weaker because the posterior gives $12.3\%$ probability to no occupied star, in which case the amplitude is unconstrained; it depends strongly on the occupancy prior. These comparisons are restricted to $1\,{\rm GeV}$.

\begin{table}[tb]
\caption{Population sensitivity at $m_\chi=1\,{\rm GeV}$, using the same $45$ stars and calibration priors. The amplitude in the zero-inflated row refers to occupied stars. The common-$\rchi$ row has a different physical-fraction prior support. Bayes factors compare each hypothesis with the same null at this fixed particle mass; they are not marginalized over $m_\chi$.}
\label{tab:marginalpopulation}
\begin{ruledtabular}
\begin{tabular}{lcc}
Population & $95\%$ upper limit & $\ln B_{10}$\\
\hline
Common $u$ & $u<0.162$ & $-2.52$\\
Common $f_\chi$ & $f_\chi<8.65\times10^{-3}$ & $-1.88$\\
Zero-inflated $u$ & $u<0.649$ & $-1.73$\\
\end{tabular}
\end{ruledtabular}
\end{table}

Because the model approaches the standard one continuously as $\rchi\to0$, the Bayes factor depends on the prior volume of the extra parameter, while the credible limit does not as long as the prior extends beyond the scale the data constrain. Table~\ref{tab:prior-sensitivity} varies the endpoint of the flat prior on $u\in[0,u_{\max}]$ at fixed calibration, so that $\pi(u=0)=1/u_{\max}$ in Eq.~(\ref{eq:savage-dickey}).

\begin{table}[tb]
\caption{Dependence at fixed calibration of the Bayes factor and $95\%$ upper limits on the uniform-prior endpoint $u_{\max}$. The last three columns give $f_\chi^{95\%}$ at $m_\chi=1$, $3.16$ and $10\,{\rm GeV}$, respectively, in units of $10^{-3}$ at $M_{\rm ref}=0.6\,\Msun$. All rows are at fixed calibration; the $u_{\max}=0.25$ value of $\ln B_{10}$ equals the calibration-marginalized headline value only by coincidence.}
\label{tab:prior-sensitivity}
\begin{ruledtabular}
\begin{tabular}{ccccccc}
$u_{\max}$ & $\pi(0)$ & $p(0\,|\,D)$ & $\ln B_{10}$ & $f_\chi^{95\%}(1)$ & $f_\chi^{95\%}(3.16)$ & $f_\chi^{95\%}(10)$\\
\hline
$1.00$ & $1$ & $6.5$ & $-1.88$ & $4.6$ & $4.5$ & $0.84$\\
$0.50$ & $2$ & $9.1$ & $-1.51$ & $4.6$ & $3.6$ & $0.42$\\
$0.25$ & $4$ & $13.6$ & $-1.23$ & $4.6$ & $2.0$ & $0.21$\\
$0.10$ & $10$ & $25.3$ & $-0.93$ & $4.6$ & $0.84$ & $0.085$\\
$0.05$ & $20$ & $41.7$ & $-0.74$ & $3.6$ & $0.42$ & $0.042$\\
$0.01$ & $100$ & $142.8$ & $-0.36$ & $0.82$ & $0.085$ & $0.0085$\\
\end{tabular}
\end{ruledtabular}
\end{table}

The preference for the standard model weakens monotonically as the prior is narrowed, from $B_{01}\simeq6.5$ at $u_{\max}=1$ to $1.4$ at $u_{\max}=0.01$. This is the Lindley--Bartlett behavior: the evidence for $\mathcal M_0$ is mostly an Occam penalty for prior volume the data exclude, so $\ln B_{10}$ is attached to the prior of Eq.~(\ref{eq:u-prior}). The particle-mass prior enters in the same way, because the marginal is weighted toward high $\mchi$, where $f_\chi^{\max}$ is small and the data constrain $u$ weakly; Bayes factors from structural models with different ceilings are therefore not comparable. The credible limit behaves differently. At fixed calibration and $1\,{\rm GeV}$ it is unchanged down to $u_{\max}=0.25$ and changes by $-0.6\%$ at $u_{\max}=0.1$; for $u_{\max}=0.05$ and $0.01$ the prior itself ends below the data-driven limit. Near the ceiling the limit follows the prior: at $3.16\,{\rm GeV}$, where $f_\chi^{95\%}/f_\chi^{\max}=0.50$, $u_{\max}=0.5$ changes it by $-19\%$. With the calibration marginalized the posterior extends to larger $u$ ($u_{95}=0.38$ at $1.6\,{\rm GeV}$), so a truncation at $u_{\max}=0.25$ cuts into it above about $1\,{\rm GeV}$. Replacing the flat prior by $\pi(u)=2(1-u)$ or $2u$ gives $13.6$ or $18.1\times10^{-3}$ at $1\,{\rm GeV}$, against $14.1\times10^{-3}$.

\bibliography{references}

\end{document}